# Intelligent Visual Information Processing by Diffractive Wavelet Transforms

*Yichuan Wang,[1#] Yuxiang Sun,[1#] Xuan Yu,[1#] Shengjie He,[1#] Xingzhe Cui,[1] Tao Chen,[2] Kaiyang Wang,[1] Yubin Fan,[1,3] Geyang Qu,[1] Chunlin Ji,[4] Ruopeng Liu,[4] and Jingtian Hu [1,5,6*]*

[1]Ministry of Industry and Information Technology Key Lab of Micro-Nano Optoelectronic Information System, Guangdong Provincial Key Laboratory of Semiconductor Optoelectronic Materials and Intelligent Photonic Systems, Harbin Institute of Technology, Shenzhen, China.

[2]School of Science and Engineering, The Chinese University of Hong Kong (Shenzhen), Shenzhen, Guangdong, China.

[3]Pengcheng Laboratory, Shenzhen, China.

[4]Kuang-Chi Institute of Advanced Technology, Shenzhen, China

[5]Quantum Science Center of Guangdong-Hong Kong-Macao Greater Bay Area, Shenzhen, China.

[6]Key Laboratory of Photonic Technology for Integrated Sensing and Communication, Ministry of Education, Guangdong University of Technology, Guangzhou, China.

[#]equal contribution

*Corresponding Authors

## Abstract

Diffractive networks have received considerable attention as fast, pre-sensor processors for free-space visual information. Their applications, however, have been restricted to relatively simple tasks due to the limited learning capabilities of these optical models. This paper reports fast, versatile visual information processing by free-space diffractive computing that leverages wavelet transforms, which can capture multiscale features from visual data. By decomposing signed wavelet transform matrix into two non-negative operators, we realized the physical implementation of any wavelets (e.g. Haar, Daubechies 2, coiflet 1, and biorthogonal 2.2) via a pair of diffractive networks, where the difference between the two optical outputs formed the wavelet-transformed results. Such all-optical processors enabled high-fidelity image fusion that could combine images captured with different focal depths into a single all-in-focus image. We further demonstrated a powerful optoelectronic vision processor for image denoising by combining our diffractive wavelet processors with a digital convolutional network architecture. Experimentally, we validated this free-space optical approach to wavelet transformations using a reflection-mode diffractive network based on a spatial light modulator. This work established diffractive networks as a broadly applicable pre-sensor module with diverse applications in intelligent visual information processing.

# 1. Introduction

Intelligent processing of visual information is crucial for diverse applications ranging from computational imaging[1-4] and biomedical diagnosis[5, 6] to autonomous driving[7, 8] and logistics[9, 10]. These technologies are commonly empowered by deep-learning models such as convolutional neural networks[11-15] and transformers[16, 17], which obtain deep, multi-level understandings of visual data through learning from abundant data[18, 19]. Such learning processes allow the models to develop essential feature representations for the recognition of patterns[20] from images and the retrieval of rich, multidimensional information of photons including phase[21-24], polarization[25, 26], and wavelength[27, 28], which are typically lost when recorded by the common intensity-only detectors[29, 30]. However, the outstanding learning capabilities of neural networks come at a cost of increasing model sizes, which require tremendous computing power and energy consumption[31, 32]. In edge devices that often operate in resource-limited conditions, portable vision platforms with low latency and high energy efficiency are still needed.

Diffractive networks[33, 34] can process visual information at near-zero latency and energy consumption, which directly address the need for operation in resource-limited edge devices[35-44]. These all-optical platforms seamlessly integrate sensing and computing capabilities to perform tasks including the classification[45-49], transformation[50-54], and generation[55-58] of visual data in a computer-free manner. As free-space photonic devices, diffractive layers can also manipulate and process multiple degrees of freedom of the optical field, including phase[59-61], dispersion[60, 62], and polarization[63-65], all of which electronic sensors cannot directly access. Their model capacity, however, remains more limited than that of contemporary electronic convolutional networks, most notably because the physical processes within a diffractive network lack strong nonlinearities that endow electronic networks with representational power[66, 67]. Therefore, direct replacement of state-of-the-art vision models with diffractive computing modules is still unfeasible.

In this context, wavelet transforms have demonstrated versatile image-processing capabilities based on simple and structured linear operations[68], which can be readily realized through optical computing[69]. Unlike the Fourier transform[70] and the discrete cosine transform[71] that isolate spatial modes in a delocalized manner or within a fixed block size, wavelet transforms exhibit the unique ability to capture simultaneously the location, scale, and orientation of image features[68]. Also, wavelet transforms include numerous types of basis functions[72] that are developed and optimized for diverse image processing applications that require varied feature representations[73]. For example, Haar wavelets can extract sharp, localized features for applications such as edge extraction and image denoising[74], whereas Daubechies wavelets with smooth functions are commonly used for image fusion[75, 76]. However, the realization of wavelet transforms with free-space optical computing and integration existing image processing pipelines are still lacking.

Here we show all-optical wavelet transforms through free-space diffractive computing with applications in intelligent visual information processing. The diffractive processors consisting of a series of phase-modulation layers were trained in a deep-learning-based process to transform input optical fields into wavelet subbands at the detector plane. Since optical powers were non-negative, we realized signed computations using two independently optimized diffractive networks, which respectively implemented the positive and negative routes of the transformation components, and the difference between these routes yielded the signed wavelet coefficients. This design framework allows us to develop high-fidelity optical processors for arbitrary wavelet bases including Haar, Daubechies 2 (db2), coiflet 1 (coif1), and biorthogonal 2.2 (bior2.2) to meet the needs of diverse image-processing pipelines. We demonstrated the capabilities of our diffractive wavelet processors for multi-focus image fusion, where sharp, in-focus regions from source images were selected based on optically computed wavelet coefficients (with db2 wavelets) to obtain a single all-in-focus image. The optical realization of Haar transforms could also integrate seamlessly into a wavelet-enabled convolutional neural network to recover degraded image through optoelectronic computing. We further demonstrated the realization of these all-optical wavelet transforms in reflection mode by loading the phase profiles onto a spatial light modulator (SLM) and validated their capabilities of image processing experimentally. Overall, this work demonstrated the ability of diffractive wavelet processing as a versatile pre-sensor computing module for low-latency and energy-efficient machine vision.

## 2. Results and Discussion

### 2.1 Architecture and design principles of diffractive wavelet processors

We first established numerical models of the diffractive wavelet processors through a deep-learning-based training process, which was applicable to the optical realization of all wavelet families. **Figure 1a** shows a side-by-side comparison between the processing pipeline based on our diffractive wavelet transforms and the conventional digital approach. For a typical digital image processing pipeline, the wavelet operator defined by a set of convolutional kernels transforms an input image into four subbands (see **Methods** for the subband notation), where low-low (LL) subband is simply a downsampled version of the original image, low-high (LH) and high-low (HL) subbands capture the features along horizontal and vertical directions respectively, and high-high (HH) subband captures both horizontal and vertical features[68]. Our diffractive processors were designed to optically generate all four subbands from input wavefronts (where the intensity/phase distributions represent the input image patches) via a single-pass transmission through successive phase-modulation layers (Figure 1a, lower). Importantly, since wavelet transforms are signed and can produce both positive and negative outputs, we separated its computing process into two non-negative operators which were implemented by a pair of diffractive networks, respectively (see **Methods** for details). The signed results of the transform were obtained as the difference between the two optical outputs.

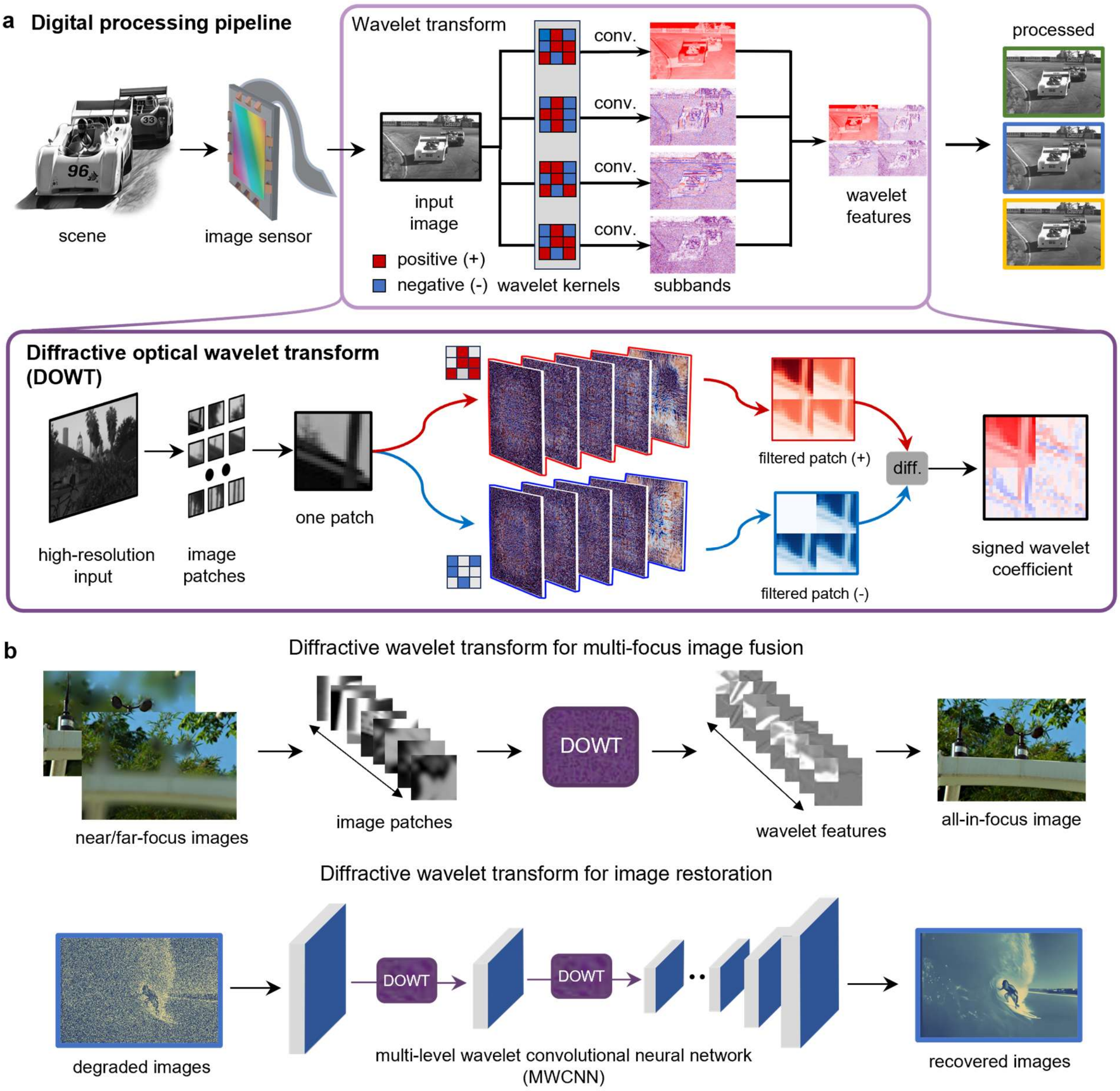

**Figure 1: Diffractive optical wavelet transforms for visual information processing.** (**a**) Realization of signed wavelet transforms by a pair of diffractive networks (lower) in comparison with the conventional digital wavelet processing (upper). (**b**) Integration of the diffractive processor into numerous hybrid image processing pipelines/systems, where the optical wavelet transforms played a role in multi-focus image fusion and a multi-level wavelet convolutional neural network for image restoration.

To develop such free-space processors, we adopted a deep-learning-based training process where the phase-delay values of diffractive layers were treated as the trainable parameters. In the forward model of this process, images were represented by the optical intensity as the input of the diffractive network. Then, such optical wavefronts were processed by the successive diffractive layers and differentiable simulation of free-space wave propagation (i.e. the angular spectrum method), forming the transformed feature images at the output plane (see **Methods** for details). Notably, the two routes of diffractive networks to execute positive and negative wavelet transforms were optimized separately following the abovementioned forward model but with different ground-truth images for loss calculation. Specifically, the training and validation datasets were adapted from the BSDS500 image dataset,[77] a widely used benchmark of natural images with the multiscale edges and textures. We randomly cropped it into patches and generated the corresponding label/ground-truth images of the two signed optical routes via digital convolution with the positive and negative coefficients of the wavelet kernels, respectively (see **Methods** for details of dataset preparation). The trained models were tested using DIV2K dataset[78] consisting of high-resolution natural photos from diverse scenes to evaluate the transformation fidelity and generalizability (see **Methods** for the details for blind test).

In addition, practical image processing tasks (such as image restoration[74] and multi-focus image fusion[79]) often require the synergy between wavelet transforms and operations such as convolution, nonlinear activation, coefficient selection, and inverse wavelet transformation. **Figure 1b** shows the application of the processor into two representative examples of hybrid optoelectronic pipelines. In a demonstration of multi-focus image fusion, our diffractive wavelet processors played a major role in computing the depth masks that are essential to generate all-in-focus images from partially defocused inputs. We also showed that these optical wavelet operators could integrate seamlessly with a digital convolutional neural network to enable hybrid optoelectronic image restoration of noise-degraded images.

## 2.2 Benchmark tests for diffractive wavelet transforms

We first numerically tested the accuracy of our all-optical wavelet transforms relative to the digital kernels on processing natural images with broad categories of visual content. For each wavelet basis, the diffractive processors designated for the positive and negative routes implemented the two non-negative convolution operations that the corresponding filter coefficients specified, respectively. **Figure 2a** shows the shared optical configuration for the realization of all four wavelet bases. The axial distances from the input plane to the first diffractive layer, between successive diffractive layers, and from the last diffractive layer to the output plane were all set to $150\lambda$, where $\lambda = 632$ nm was the operation wavelength. Each diffractive layer consisted of $300 \times 300$ neurons, where each unit had a size of $0.47\lambda$ and a trainable phase delay coefficient in the range of $0$-$2\pi$. To examine how the axial distances and the number of diffractive layers affected the accuracy of the recovered coefficients, we trained and evaluated processors over a range of interlayer spacings (see **Supplementary Fig. S1**) as well as with different numbers of diffractive layers (see **Supplementary Fig. S2**). For the training, we adopted a hybrid loss function based on mean squared error (MSE) and structural similarity index measure (SSIM) to quantify the errors of the diffractive networks by comparing their output feature maps with the desired outputs of the positive and negative wavelet kernels (see **Methods** for details).

**Figure 2b** shows the trained phase profiles of the five layers for the positive and the negative routes of Haar basis. In the phase profiles of both branches, the optimized diffractive layers exhibited high-frequency features for generating the fine details of the subbands as well as smooth envelop structures for coarse wavefront modulation. The last layers showed significantly smoother features in groups of localized patterns likely for spatially separating the four subbands on the detector plane. The corresponding layers of the two routes had similar phase distributions, as both routes were designed to produce similar spatial arrangements of the subbands at the detector plane. Diffractive networks for the other three bases were trained under the same settings, whereas their phase profiles were optimized independently for the corresponding target transforms (see **Supplementary Fig. S3-5** for their designs). To assess the generalization of the trained processors, the processors were evaluated on patches randomly cropped from DIV2K dataset, which were completely isolated from the diffractive network during training. **Figure 2c** shows the quantitative testing results for all four pairs of diffractive wavelet processors. In this evaluation, the signed wavelet features obtained by subtracting the outputs of the two optical routes were compared with the ground truths, i.e. the output of the target digital wavelet transform when applied to the same image patches. Remarkably, the trained diffractive networks achieved SSIM up to 0.99 and peak signal-to-noise ratio (PSNR) up to 54 dB, which indicated a close agreement with their digital counterparts. These results numerically confirmed that diffractive optical networks could perform the wavelet transform for diverse wavelet bases with high accuracy across unseen natural inputs of diverse texture patterns, retaining both the low-frequency and the high-frequency subbands.

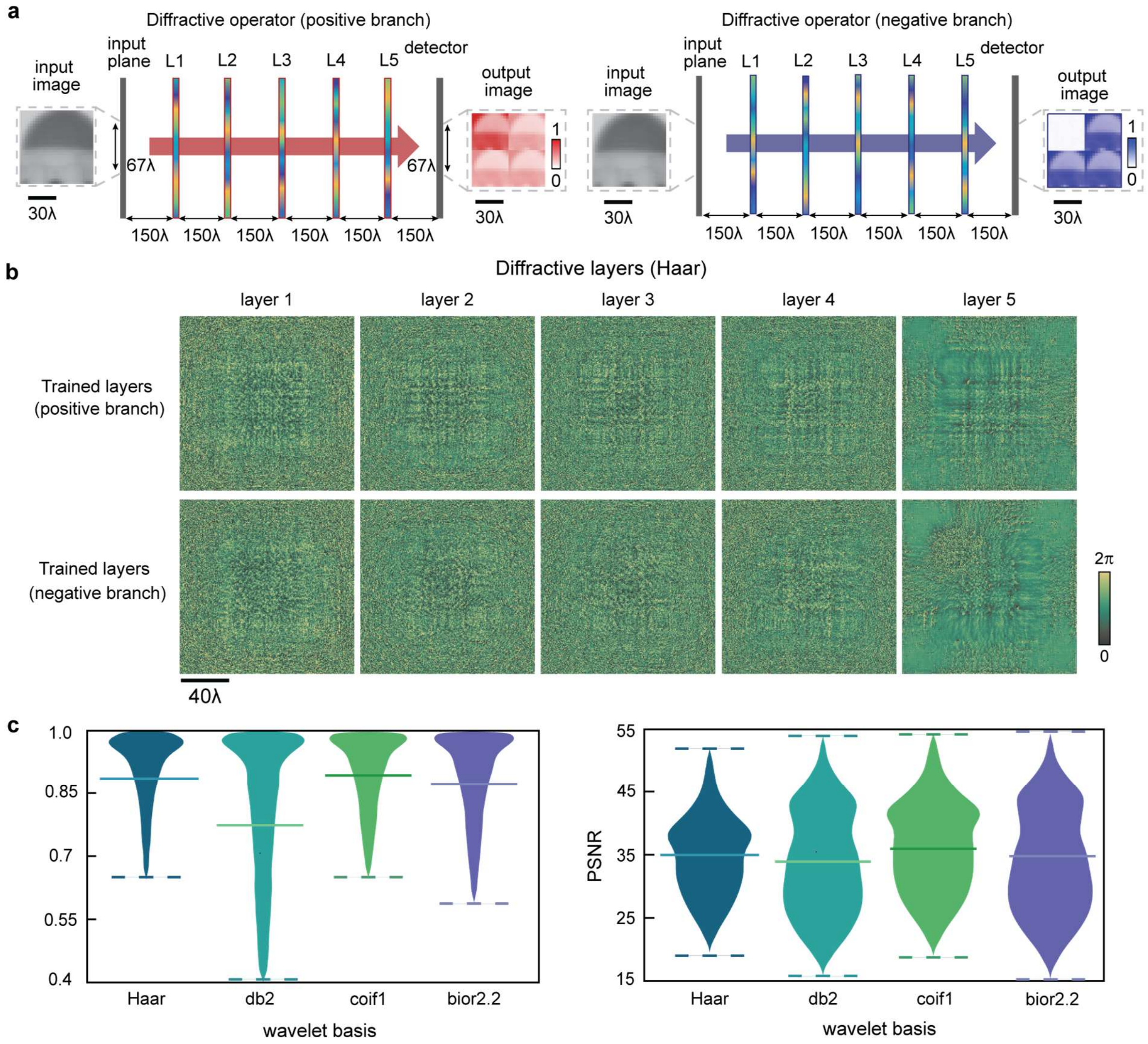

**Figure 2: Optimized designs of the diffractive wavelet processors and their external generalization performance on grayscale image patches from high-resolution natural images.** (**a**) Schemes showing the optical configuration of the diffractive processors for the positive (left) and negative (right) routes of the wavelet operator, where an optically represented image patch propagated through five diffractive layers and formed a $2\times2$ subband intensity pattern on the detector. (**b**) Phase profiles of the five layers optimized for the Haar basis in the two routes. (**c**) Quantitative analysis of the external generalization performance of the wavelet coefficients obtained by subtracting the negative route output from the positive route output against the digital wavelet transform on grayscale patches from the DIV2K test set for the Haar, db2, coif1 and bior2.2 bases, evaluated by SSIM and PSNR. The width of each violin indicated the relative number of image pairs in that interval, and the solid horizontal line marked the mean value, the dashed lines marked the minimum and maximum values.

**Figure 3** further shows the optical outputs for all four wavelet bases on several representative image patches from DIV2K dataset, together with the corresponding ground truth obtained from the numerical wavelet transform. Strikingly, these optically computed wavelet feature maps showed superb accordance with the ground truth even for the fine, sharp features with only minor deviations from the numerically computed results. Contours and orientations of the features were preserved by the optical approach in all four bases, as expected from the high benchmark scores (as reported in Figure 2c). Importantly, the diffractive processors could reproduce the uniqueness of the different wavelet families, where Haar wavelet captured every boundary as a compact block with straight boundaries while the db2 and coif1 wavelets exhibited smoother coefficients at the same locations and responded more weakly wherever the boundaries were not pronounced. In comparison, the bior2.2 wavelet produced the faintest coefficient maps of the four bases, indicating that the image content was concentrated into a small number of strong responses while the remaining coefficients stayed close to zero, a property that was commonly exploited in image compression[80]. These results confirmed that the diffractive network could implement the coefficients of common major wavelet bases with extraordinary fidelity, demonstrating the potential of this pre-sensor optical approach for vision tasks.

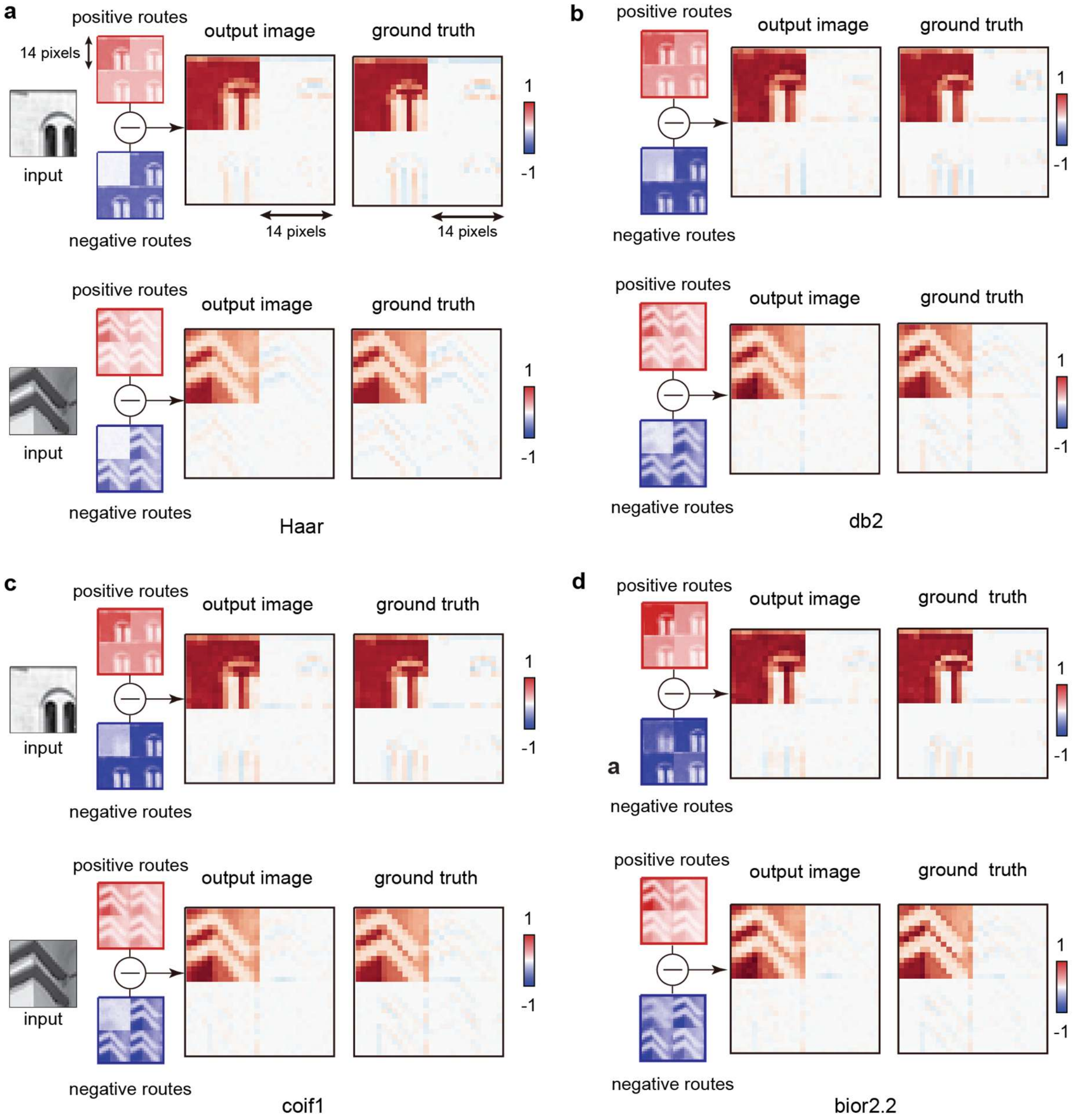

**Figure 3: External generalization of all-optical diffractive wavelet transforms to four major types of wavelet bases.** Diffractive-networks-computed outputs for (**a**) Haar, (**b**) db2, (**c**) coif1, and (**d**) bior2.2 wavelets, including the positive and negative routes for natural-image patches of DIV2K dataset. For each basis, the signed wavelet coefficient shown on the right was obtained by subtracting the negative-route output from the positive-route one, and was compared with the target of the numerical wavelet transform.

## 2.3 Multi-focus image fusion using optically extracted wavelet

We further demonstrated that the all-optical wavelet transforms could be readily integrated into the image-processing pipelines for real-world vision tasks. In particular, we applied these diffractive networks in multi-focus image fusion, a representative application of wavelet transforms that merged images acquired at different focal depths into an all-in-focus image. We adopted the db2 wavelet basis for image fusion because this wavelet provided a good balance between spatial localization**,** smoothness, and computational efficiency, enabling effective extraction of focus-related edge and texture information. **Figure 4a** shows the overall patch-wise image fusion workflow. Partially defocused images captured at two focal planes were processed by the pair of diffractive wavelet processors in a patch-by-patch manner and stitched back to recover the full coefficient maps of the two inputs A and B, respectively. **Figure 4b** shows the extraction of local focus activity by summing up the LH, HL, and HH subbands. Such summation provided an effective indicator for sharp, in-focus regions that included more high-spatial-frequency modes than defocused regions. The two activity maps of inputs A and B were compared in a pixel-by-pixel manner, and each pixel was assigned to the input with the larger local focus activity, forming a binary focus map. To avoid artificial boundaries in the fused image, the binary focus map was Gaussian smoothed, and the smoothed map was then used as a weight to combine the coefficient maps of inputs A and B. Subsequently, the fused coefficients were transformed back with the inverse wavelet transform (IWT), and the resulting patches were combined by weighted averaging over the overlapping regions to suppress stitching errors and produce the all-in-focus images. The intermediate results produced at every node of the patch-level fusion pipeline are provided in **Supplementary Figs. S6-7**, together with the corresponding digital counterparts.

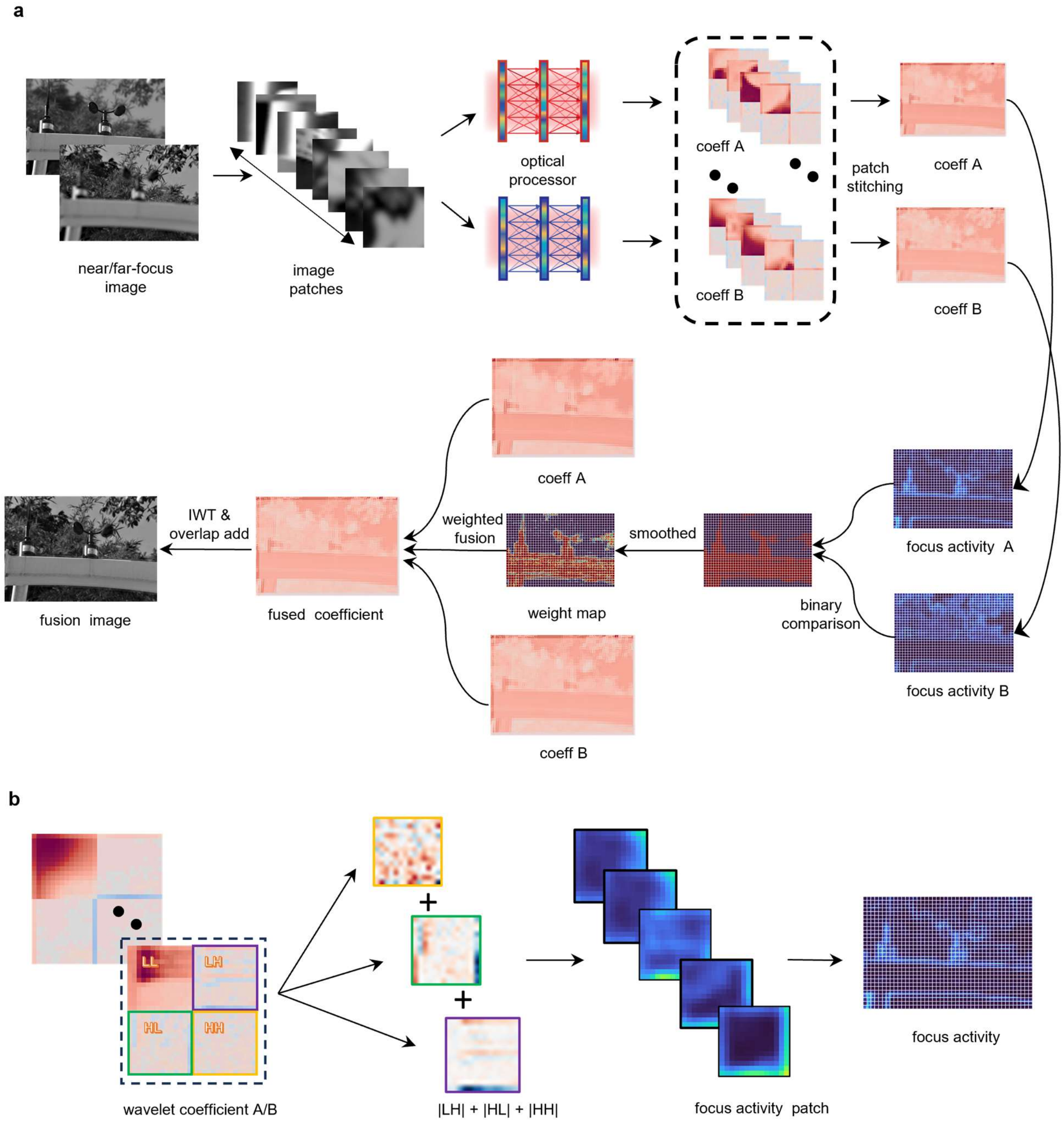

**Figure 4: Workflow of multi-focus image fusion enabled by diffractive optical wavelet transform.** (**a**) Scheme depicting the image fusion pipeline, where the coefficient patches recovered by the optical processors were stitched back to full size and used to compute a smoothed weight map for fusing the inputs; the fused coefficients were reconstructed by inverse wavelet transform with overlap addition. (**b**) Computation of the focus activity, in which the signed coefficients of the two inputs were decomposed into LL, LH, HL and HH subbands and the sum of the three detail subbands gave the focus activity used to build the weight map. For this process, only the wavelet decomposition was carried out optically; the subsequent fusion and reconstruction stages remained in the digital domain.

To evaluate the image-fusion performance and the generalizability of our optical processors, we used Real-MFF test set[81] which was specifically designed for multi-focus image fusion and contained diverse everyday scenes (see **Methods** for the details), without any modification or retraining of the diffractive processors. **Figure 5** shows representative multi-focus fusion results obtained with the optical wavelet processor and the digital wavelet transform on Real-MFF test set using the db2 basis. To visualize how the wavelet coefficients localize the in-focus object during fusion, we showed the fusion weight maps drawn on the patch grid of the processor. In these maps, the red and purple regions indicated the pixels taken from the near-focus and far-focus inputs, respectively, and the boundary between them followed the outline of the in-focus object. As shown from the results, the optically fused images successfully retrieved the focused content from the two inputs, demonstrating superb accordance with the all-in-focus reference. In a follow-up quantitative analysis using 710 test images, our final fused images achieved a mean SSIM of 0.92 within the range of 0.84–0.99 compared to the all-in-focus ground-truth (see **Supplementary Fig. S8** for quantitative analysis). Although the weight maps showed that the optical and digital results still differed in some patches, these differences occurred mostly in the far background regions where objects often lay between the two focal planes, so that neither input was sharp. In this case, a small error in the optical coefficients was then enough to flip the binary decision for a patch but such errors had negligible effects on the quality of the generated in-focused images (see **Supplementary Fig. S9** for more signed wavelet coefficients). Apart from the differences between the optical and digital weight maps described above, the optical results of wavelet transforms matched the digital counterparts. In the regions where both source images showed the objects as blurred, the smoothed weight stayed near 0.5, which made each fused coefficient the mean of the two source images and kept the background varying gradually instead of showing abrupt steps. At the reconstruction stage the patches were combined by a weighted average over the strips of pixels shared with neighboring patches, which gave each patch a lower weight near its borders and made the patch seams less visible in the fused image. These results further confirmed the outstanding performance of the diffractive wavelet processor in image-processing tasks that operate on wavelet coefficients and pointed to its promise for pre-sensor visual information processing.

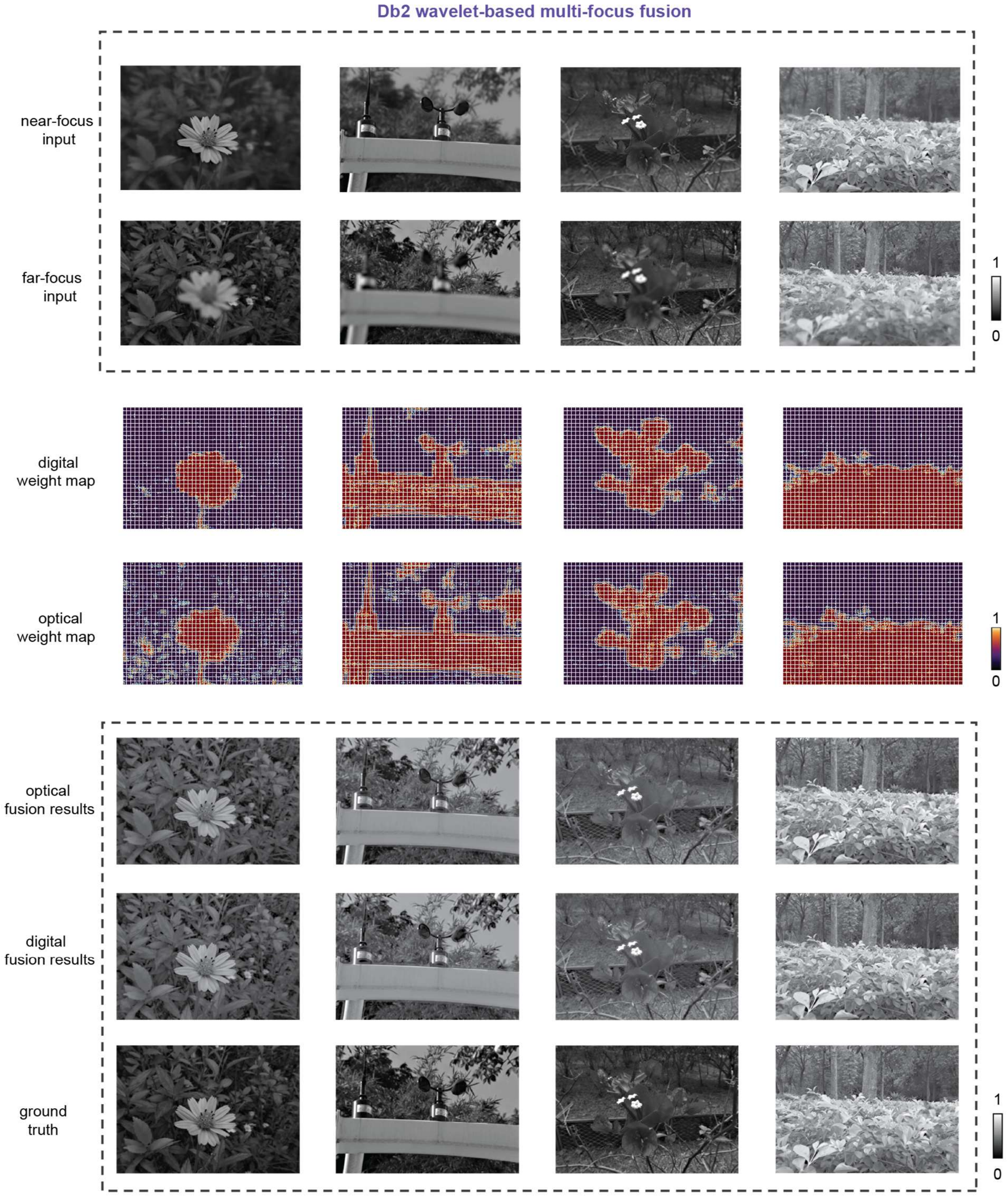

**Figure 5: Representative multi-focus fusion results obtained by the optical wavelet processors in side-by-side comparison with the digital wavelet transform.** The near-focus and far-focus blurred inputs were fused using the db2 basis. The weight maps, which were shown for the optical and the digital routes, indicated how the wavelet coefficients of the near-focus and far-focus inputs were weighted across the image during fusion. Fusion results of four image pairs were compared with the all-in-focus ground truth. The Real-MFF dataset was used for this test.

## 2.4 Hybrid optoelectronic multi-level wavelet convolutional neural network

Wavelet transforms can also collaborate with artificial neural networks to enable powerful and unified frameworks for sophisticated image restoration tasks. In particular, multi-level wavelet convolutional neural network (MWCNN) integrates a hierarchy of wavelet decomposition, cascaded convolutional recovery, and inverse wavelet reconstruction for denoising, single-image super-resolution, and JPEG artifact removal[74]. Therefore, we further proceeded to demonstrate that our optical wavelet transform was also compatible with this architecture in a hybrid optoelectronic framework to perform effective image denoising. **Figure 6** shows the workflow of our hybrid optoelectronic neural-network architecture for image denoising. In our implementation that retained the U-shaped layout of the original network, the wavelet transform was performed optically by the diffractive processors in synergy with the multiple subsequent digital convolution layers to extract deep image features in the wavelet domain. In each wavelet–convolution stage, the hybrid wavelet–CNN feature extraction processed the four subbands of each feature map jointly with the same convolutional kernel, which was equivalent to convolving at the resolution of the image entering the optical wavelet transform and thereby enlarged the receptive field[74]. We tested the hybrid optoelectronic network on Gaussian denoising using the image data from the benchmark test sets and degradation settings defined by this family of wavelet-domain restoration networks (see **Methods** for details of dataset preparation)[74], without any modification or retraining of the diffractive processors. To verify the accuracy of the optically recovered wavelet coefficients, we used an all-electronic baseline network that followed the same data-processing pipeline as the hybrid optoelectronic network.

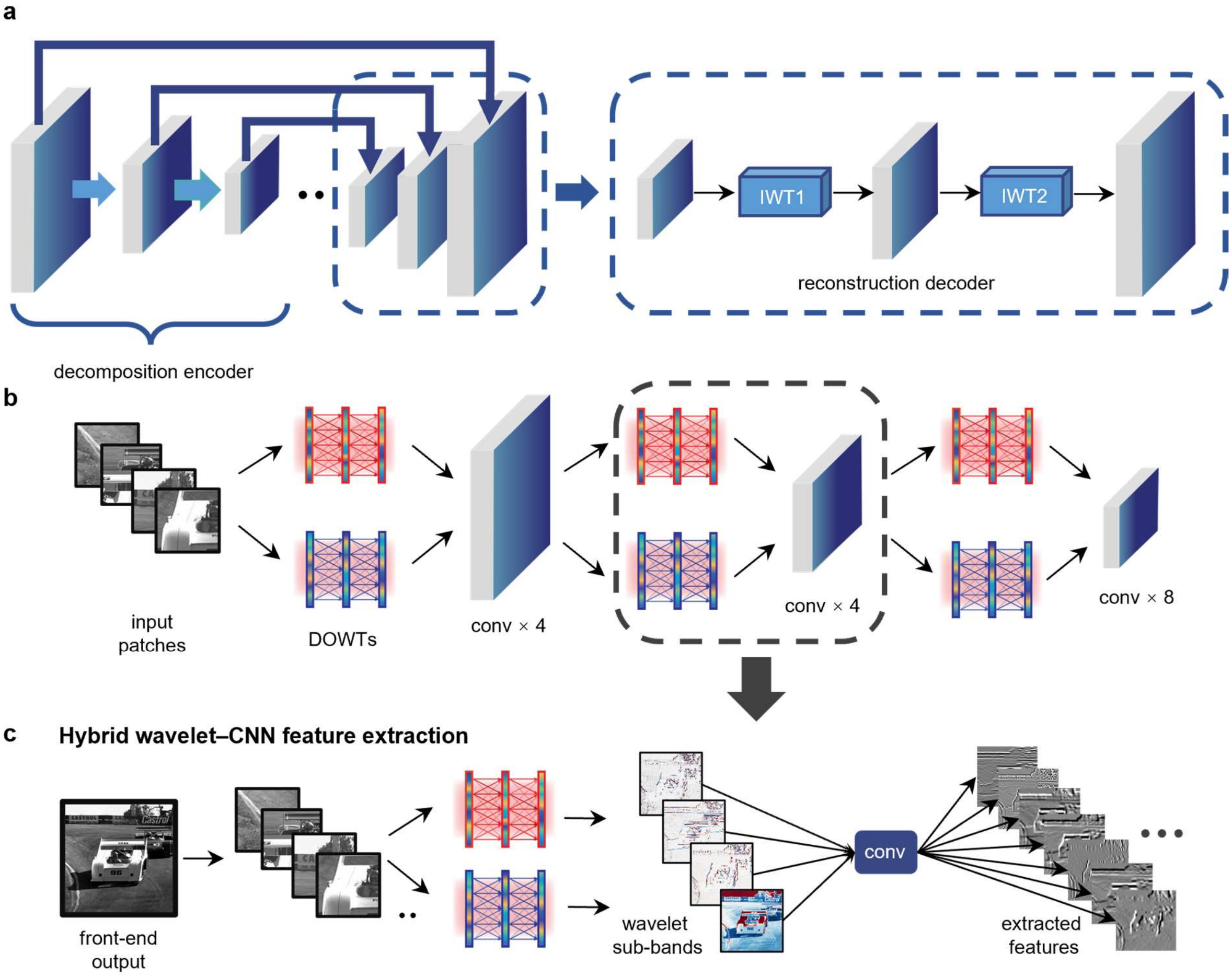

**Figure 6: Optoelectronic implementation of the multi-level wavelet convolutional neural network.** (**a**) architecture of the original network, in which the decomposition encoder and the reconstruction decoder were connected as in a U-shaped network, and the decoder restored the image through inverse wavelet transforms. (**b**) in our implementation, the three forward Haar-transform nodes of the encoder were replaced by the trained optical wavelet processors, while the released convolutional and batch-normalization layers were retained. (**c**) alternating feature extraction by the optical wavelet transform and the convolutional layers in the front-end encoder.

**Figure 7** shows the denoising results of our hybrid optoelectronic network for representative test images from BSD68[82, 83]. Notably, our hybrid optoelectronic network effectively suppressed the noise in the reconstructed images so that the object outlines and the scene layout were effectively recovered from the degraded inputs. Quantitatively, the PSNR of the output by our hybrid optoelectronic network (averaged over the test set) increased from 20 dB for the degraded inputs to 25 dB for the reconstructed images, and the mean SSIM reached 0.76. The reconstructed images appeared blurrier than the ground-truth crops and carried minor artifacts in the finest features, because the downsampling in the optical wavelet transform reduced the feature maps to a coarser grid and lost the high-frequency detail beyond that grid, and because the slight deviations in the optically recovered coefficients accumulated across the cascaded stages. This blurring arose from the shared architecture rather than from the optical coefficient recovery, so the close agreement between the optical and digital routes still showed that the optical coefficients preserved the wavelet spatial information required for restoration. While the network achieved these quantitative improvements, the reconstructed images remained blurrier than the ground-truth crops and carried minor artifacts in the finest features, which we attribute to the coarser sampling grid in the optical wavelet transform and to the cumulative deviations in the optically recovered coefficients. Despite this, the reconstructed images showed only a marginal reduction in quality, yet maintained a high performance. The remaining blurring could be reduced by training an optical wavelet transform with a larger input and output interface, adjusting the convolution kernel size, the number of channels and the architecture of the electronic network, or changing the size of the image patches. The intermediate feature maps recorded from the input patch to the restored output and the optically recovered wavelet coefficients are provided in **Supplementary Figs. S10-11**, respectively. Overall, our optical wavelet transform demonstrated the ability to produce feature maps from inputs that were never seen during training, demonstrating the generalization capability of our diffractive processors in practical hybrid optoelectronic neural networks. Even after successive levels of decomposition, the intermediate feature maps were still recovered by the corresponding number of inverse wavelet transforms, demonstrating the robustness of our optical wavelet transform in applications that require a hierarchy of wavelet transforms.

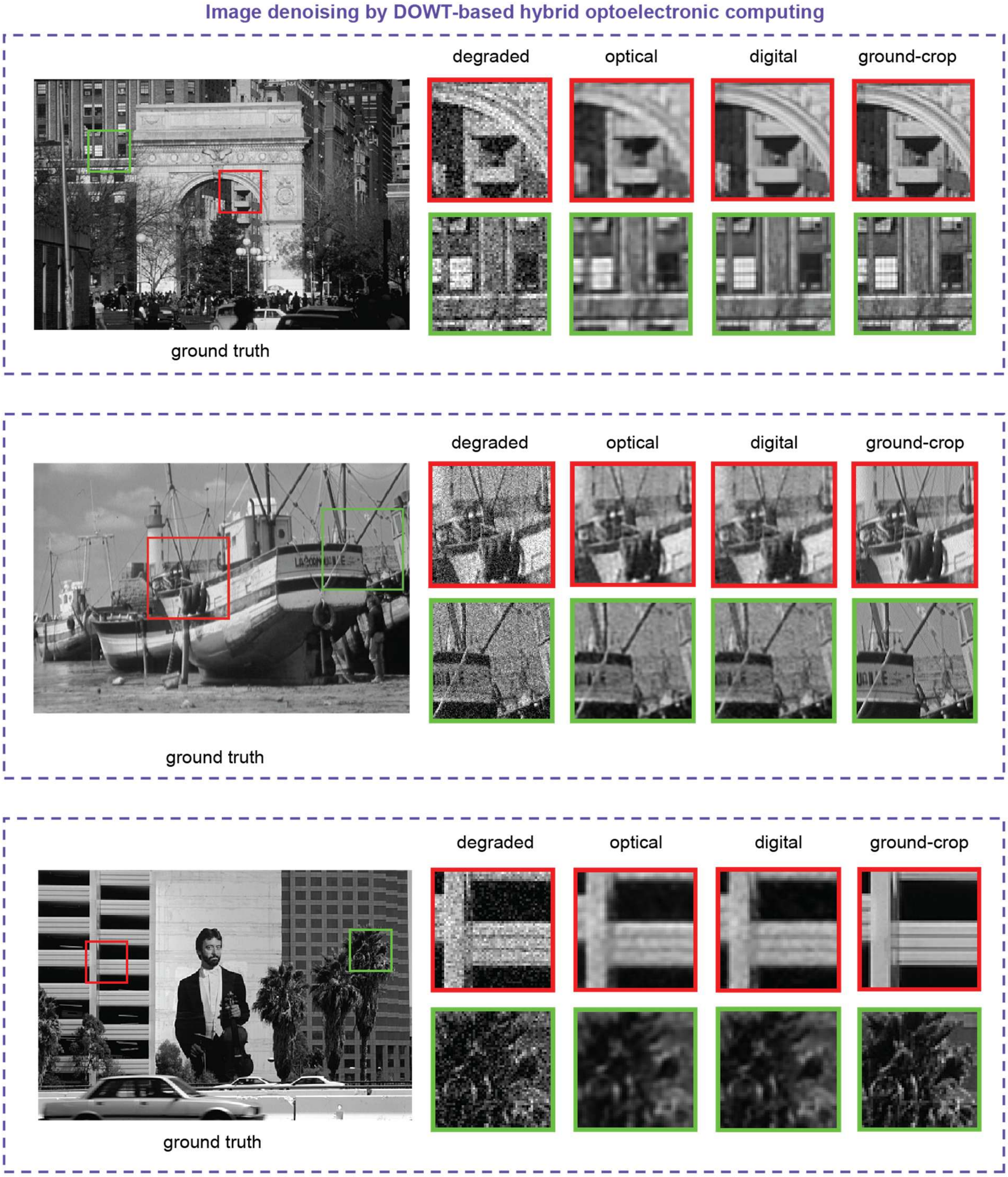

**Figure 7: Representative denoising results by the multi-level wavelet convolutional neural network based on the optical wavelet processors in comparison with digital wavelet transform.** Imaging processing results for three image patches selected from BSD68, comparing the degraded inputs, the outputs obtained with the optical coefficients, the outputs obtained with the digital coefficients and the ground-truth crops. The noise level was $\sigma = 25$. The digital results were produced by the same network architecture as the optical route, with the optical wavelet transform replaced by its digital counterpart, so that the comparison isolated the effect of the optical coefficients.

## 2.5 Experimental demonstration of all-optical diffractive wavelet processor

We experimentally validated the diffractive wavelet processor in reflection mode on an SLM -based optical platform. **Figure 8a** schematically shows our experimental setup consisting of an SLM and a mirror in parallel, which are placed between two pairs of lenses for beam shaping and collimation. A supercontinuum laser was spectrally filtered to a wavelength of $635 \pm 5$ nm as the light source and was compressed by a pair of lenses to illuminate a ~2.52 mm × 2.52 mm region on the SLM (for input encoding) from an incident angle of 2.319° (see **Methods** for details). In collaboration with the mirror placed 40 mm apart, the phase-modulating SLM with a unit size of 3.6 μm × 3.6 μm modulated the phase profile of the incidental beam to represent the input image and performed diffractive wavelet processing through a combination of angled wave propagation, reflection, and phase processing. The output images were enlarged and relayed to the CMOS detector by a second reflective mirror and another pair of lenses (see **Methods** for details).

**Figure 8b** shows the layout of phase profiles on the SLM panel for loading input images and their subsequent processing by the two diffractive layers. We divided the active area of the SLM (700×3600 units with a total area of 2.52 mm × 12.96 mm) into 4 regions, each of 700×700 units separated by 3.24 mm (i.e 900 SLM units). Phase-represented input images of 28×28 pixels were upsampled and loaded onto the central 320×320 pixels of the first SLM area while the second region was maintained at zero-phase as a purely reflective mirror. The two diffractive layers (each of 175×175 neurons) were loaded on the last two SLM regions, where each diffractive neuron was represented by 4×4 SLM units (i.e. 700×700 SLM units) to improve robustness to the alignment errors. We trained the network in silico using a subset of QuickDraw[84] images based on a reflection-model forward model, where the propagation was modeled by an off-axis angular spectrum method to match the experimental light path (see **Methods** for details of the model and dataset). Because our model was sensitive to experimental imperfections, we further adjusted the phase-profiles of the diffractive network for images but also demonstrated testing results for input images not used during training to reflect generalizability in these conditions (see **Supplementary Figs. S12-S13** for details). **Figure 8c** shows the experimentally measured outputs for a few representative images from the training datasets as well as test datasets, which are unused during training. Despite deviations from the simulated results, these experiments verified that our diffractive networks could realize effective wavelet transforms for diverse inputs. Importantly, the unwanted noise and speckles in the measured results likely arose from the experimental nonidealities including misalignments and phase errors of the SLM. These issues could be potentially tackled by in-situ learning approaches[85-87] for more accurate replication of simulated responses. Overall, this experimental demonstration verified the potential of our method for realizing pre-sensor computing in real-world applications.

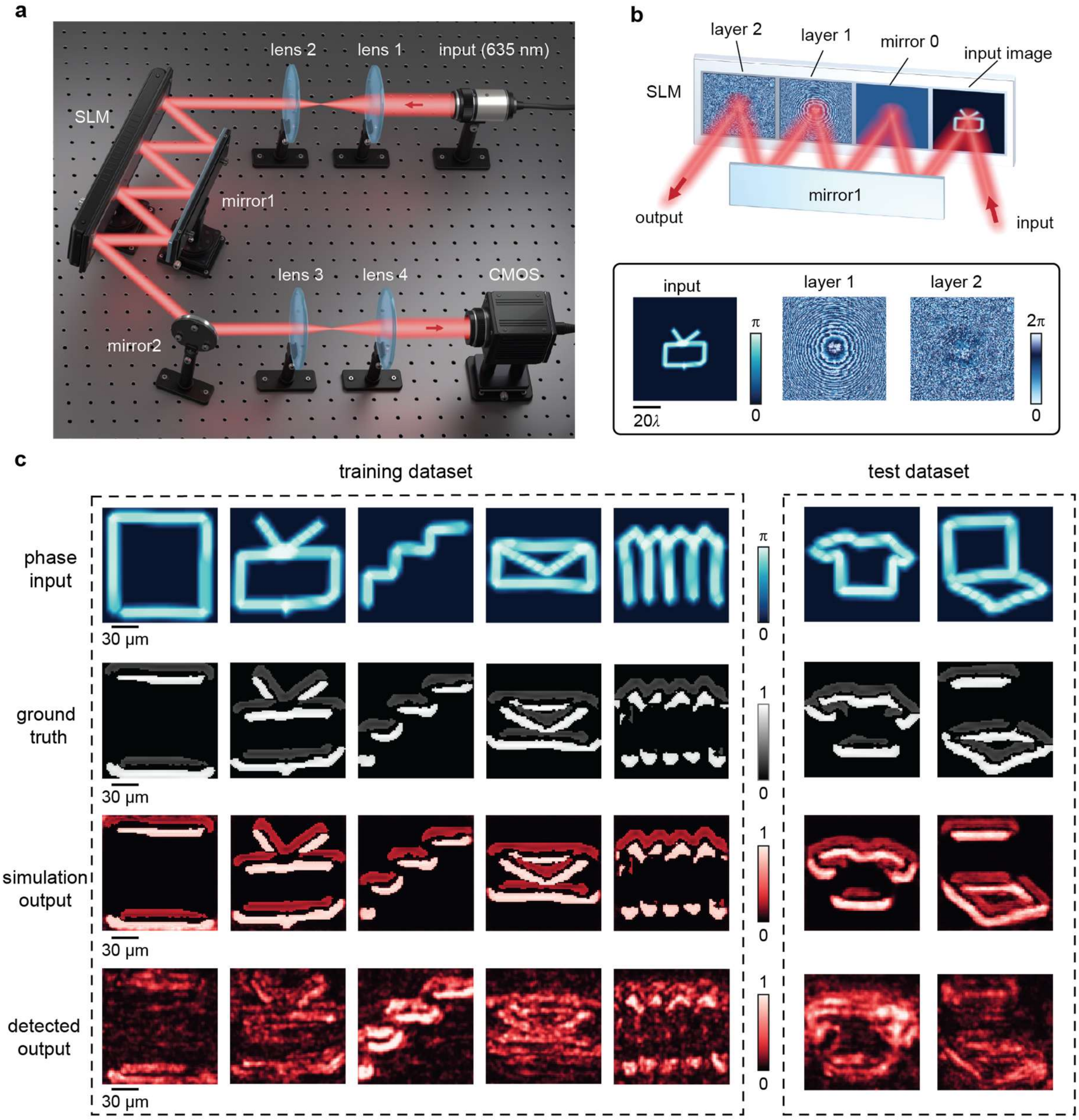

**Figure 8: Experimental demonstration of the diffractive wavelet processing in reflection mode using a spatial light modulator.** (**a**) Photograph of the optical setup and the schematic of the light path, in which the input beam was shaped by a pair of lenses, then was reflected between the SLM and the mirror, and finally relayed to the CMOS sensor by a second pair of lens 3 and lens 4. (**b**) Scheme of the folded reflective layout, in which the input image and the two diffractive layers were loaded on the SLM. (**c**) Experimental outputs of the imaging setup for QuickDraw patterns consisting of geometric shapes and outline of everyday objects, together with the input phase images and the grayscale-encoded ground truths of LH subband result of wavelet transforms. The negative and positive values of the imaging matrix were rescaled, respectively, to grayscale ranges of 40–75 and 220–255 within a single 0–255 image.

## Conclusions

In summary, we realized an all-optical wavelet transforms with diverse applications for performing intelligent, fast, pre-sensor processing of free-space visual data. This framework extended the applicability of diffractive optical networks to high-resolution natural images as a general-purpose mathematical tool. We also demonstrated that this training platform universally applied to all major types of wavelet families, thereby empowering broad categories of vision tasks. Remarkably, our diffractive processor was able to reproduce the wavelet transform with such high fidelity that the same trained processor generalized to new natural image datasets and new tasks without retraining. This work brings diffractive networks closer to the versatility of state-of-the-art vision models, allowing diffractive networks to integrate seamlessly into complex convolutional neural networks and other visual processing tasks including all-in-focus image reconstruction and image denoising. We further demonstrated wavelet subband decomposition experimentally using a spatial light modulator, confirming the feasibility and practical viability of the optical wavelet transform. Overall, this work established a general-purpose pre-sensor module that allowed integration with optoelectronic image processing pipelines, paving the way toward a broad range of intelligent vision tasks.

# METHODS

**Forward-propagation model of the diffractive wavelet processor:** The diffractive wavelet processor consisted of a pair of diffractive processors, where each consisted of a sequence of phase-modulation layers whose phase profiles were optimized through deep learning. The forward propagation of the complex optical field (i.e. input images) through the processor was modeled as an alternating sequence of free-space propagation and phase modulation by the diffractive layers. For numerical implementation, the continuous complex field on each transverse plane was discretized on a uniform two-dimensional grid. The diffractive wavelet processor contained $300 \times 300$ modulation units per layer at a lateral pitch of 300 nm, and the pixel pitch at the input and output planes was 1.5 µm, so the $28 \times 28$ pixels covered an area of $42 \times 42$ $µm^2$. To resolve the image planes and the diffractive layers on the same computational grid, a sampling grid of 150 nm was used along the $x$ and $y$ directions, which gave $2 \times 2$ grid points per modulation unit and $10 \times 10$ grid points per input and output pixel. Zero padding extended the computational plane from $600 \times 600$ to $1024 \times 1024$ grid points to suppress boundary artifacts during free-space propagation. The optical field propagated in free space successively over the axial distances between (i) the input plane and the first diffractive layer, (ii) diffractive layers $l - 1$ and $l$ for $l = 2, 3, \ldots, L$ and (iii) the final diffractive layer and the detector plane. Free-space propagation of the discretized optical field in air (refractive index $n = 1$) was calculated using the angular spectrum method based on the Rayleigh–Sommerfeld diffraction integral:

$$P_{\boldsymbol{d}} u^l(x, y) = \mathrm{F}^{-1}\left\{\mathrm{F}\left\{u^l(x, y)\right\} H\left(f_x, f_y, d\right)\right\} \tag{1}$$

where the operator $P_{\boldsymbol{d}}$ represents the free-space propagation, $u^l(x, y)$ is the 2D complex optical field profile processed by the $l^{\mathrm{th}}$ diffractive layer after propagation over an axial distance of $d$， operator $\mathrm{F}$ $\left(\mathrm{F}^{-1}\right)$ is the two-dimensional (inverse) Fourier transform, $H\left(f_x, f_y; d\right)$ is the transfer function for free-space propagation. The transfer function was calculated by the following equation:

$$H\left(f_x, f_y, d\right) = \begin{cases} \exp\left(j2\pi d\sqrt{\lambda^{-2} - f_x^2 - f_y^2}\right) & f_x^2 + f_y^2 \le \lambda^{-2} \\ 0 & f_x^2 + f_y^2 > \lambda^{-2} \end{cases} \tag{2}$$

where $\lambda$ was the illumination wavelength, $j = \sqrt{(-1)}$, $f_x$ and $f_y$ are the spatial frequencies along the $x$ and $y$ axes, respectively. Diffractive layer $l$ was characterized by the phase-only complex transmittance $t^l(x, y)$:

$$t^l(x, y) = \exp\left(j\phi^l(x, y)\right) \tag{3}$$

where $\phi^l(x, y)$ represented the phase delay applied to the optical field at coordinate $(x, y)$ by diffractive layer $l$.

The 2D complex optical fields at the output/image plane could be derived by combining Equations (1) and (3):

$$o(x, y) = P_{\boldsymbol{d_{L,L+1}}} \left[ \prod_{l=1}^{L} t^l(x, y) \cdot P_{\boldsymbol{d_{l-1,l}}} \right] i(x, y) \tag{4}$$

where $d_{l-1,l}$ represents the axial distance between the $(l-1)^{\text{th}}$ and the $l^{\text{th}}$ layers, $i(x, y)$ is the input optical field in the $x$-$y$ plane.

The digital reference for the optical wavelet transform was computed as four convolutions with the subband kernels of the selected wavelet basis:

$$g(x, y) = \begin{bmatrix} (k_{\mathrm{LL}} * p)(x, y) & (k_{\mathrm{LH}} * p)(x, y) \\ (k_{\mathrm{HL}} * p)(x, y) & (k_{\mathrm{HH}} * p)(x, y) \end{bmatrix} \tag{5}$$

where $p$ is the input patch, the convolutions were computed with a stride of two, $k_b$ is the convolution kernel of the four subbands LL, LH, HL and HH, and the block matrix remains a 2 × 2 arrangement in which each block is a 14 × 14 subband map. The convolution kernels contained signed values, so the positive part and the absolute value of the negative part were separated as two kernels:

$$k_b^{(+)} = \max\left(k_b, 0\right), k_b^{(-)} = \max\left(-k_b, 0\right), b \in \left\{\mathrm{LL}, \mathrm{LH}, \mathrm{HL}, \mathrm{HH}\right\} \tag{6}$$

The two separated kernels defined two convolution routes, and each route produced a nonnegative pattern:

$$G(x,y) = \begin{cases} \begin{bmatrix} \left(k_{\mathrm{LL}}^{(+)} * p\right)(x,y) & \left(k_{\mathrm{LH}}^{(+)} * p\right)(x,y) \\ \left(k_{\mathrm{HL}}^{(+)} * p\right)(x,y) & \left(k_{\mathrm{HH}}^{(+)} * p\right)(x,y) \end{bmatrix}, & \text{for the positive route} \\ \begin{bmatrix} \left(k_{\mathrm{LL}}^{(-)} * p\right)(x,y) & \left(k_{\mathrm{LH}}^{(-)} * p\right)(x,y) \\ \left(k_{\mathrm{HL}}^{(-)} * p\right)(x,y) & \left(k_{\mathrm{HH}}^{(-)} * p\right)(x,y) \end{bmatrix}, & \text{for the negative route} \end{cases} \tag{7}$$

The difference between the two routes recovered the transform of Equation (5)

$$g(x,y) = G^{(+)}(x,y) - G^{(-)}(x,y) \tag{8}$$

where $G^{(+)}(x,y)$ and $G^{(-)}(x,y)$ denotes the block matrices of Equation (7) for the positive and negative routes, respectively. The separation provided the basis for the optical implementation, in which the two routes were produced by two diffractive processors.

**Training loss functions and evaluation metrics:** The phase modulation coefficient of each modulation unit in the diffractive layers was optimized through a deep learning-based training process by calculating the loss function from the comparison between the amplitude of the output field and the corresponding ground truth and adjusting the network design through backpropagation of the losses. The output amplitude for computing the loss was defined as:

$$O(x,y) = \gamma \left| o(x,y) \right|, \gamma = \exp(s) \tag{9}$$

where $s$ is a trainable scalar parameter optimized together with the phase profiles of the diffractive layers. The amplitude gain $\gamma$ ensured that the output amplitude ($O(x,y)$) was scaled to the same dynamic range as the ground truth, preventing the scale set by the incident optical power and the diffraction efficiency of the passive processor from dominating the loss calculation. The gain was applied uniformly to every output position, scaling the overall amplitude of the output without changing their spatial distribution.

At digital inference, the two detector-plane intensity maps were converted into the output amplitudes $O_U(x,y)$ and $O_V(x,y)$ using square-root readout and the independently learned gains defined in Equation (9). The signed wavelet coefficients were then recovered by subtracting the negative-route output from the positive-route output:

$$C(x,y) = O_U(x,y) - O_V(x,y) \tag{10}$$

The recovered map $C(x,y)$ retained the subband arrangement $\begin{bmatrix} \mathrm{LL} & \mathrm{LH} \\ \mathrm{HL} & \mathrm{HH} \end{bmatrix}$ used for the ground truth.

In the training, we used the mean squared error (MSE) between the output and the ground-truth coefficient maps as the loss function, which is defined as follows:

$$\mathrm{MSE}\left(O(x,y), G(x,y)\right) = \frac{1}{P_{\mathrm{tot}}} \sum_{x,y} \left(O(x,y) - G(x,y)\right)^2 \tag{11}$$

where $P_{\text{tot}}$ represents the total number of coefficients in the coefficient map, $O(x, y)$ and $G(x, y)$ are the output and ground-truth coefficient values at the coordinate $(x, y)$, respectively. To prevent the subband with the largest coefficient values from dominating the loss, we used a subband-weighted MSE as our coefficient loss, which evaluated the prediction error separately within each wavelet subband and combined the four values as a weighted mean:

$$L_{\text{C}} = \frac{\sum_{b \in B} w_b \text{MSE}\left(O_b(x, y), G_b(x, y)\right)}{\sum_{b \in B} w_b} \tag{12}$$

where $B$ denotes the set of the four subbands (LL, LH, HL and HH), $O_b(x, y)$ and $G_b(x, y)$ are the output and ground-truth coefficient maps of subband $b$, and $w_b$ is the weight of that subband. Accordingly, each weight was calculated from the inverse root-mean-square value of the corresponding ground-truth coefficients:

$$w_b = \frac{\sigma_b^{-1}}{\frac{1}{4} \sum_{q \in B} \sigma_q^{-1}} \tag{13}$$

where $\sigma_b$ is the root-mean-square value of the ground-truth wavelet coefficients in subband $b$ over the training dataset. The denominator gave the four subband weights a mean value of one.

Because the wavelet transform was invertible, the four subbands could be transformed back to the input image by the inverse wavelet transform. The fidelity of the reconstructed image therefore reflected how accurately the diffractive processors produce the wavelet coefficients. To ensure that the reconstruction preserves the image structure, we used the structural similarity index measure (SSIM), which is defined as follows:

$$\text{SSIM}(A, B) = \frac{(2\mu_A \mu_B + C_1)(2\sigma_{AB} + C_2)}{(\mu_A^2 + \mu_B^2 + C_1)(\sigma_A^2 + \sigma_B^2 + C_2)} \tag{14}$$

where $\mu_A$ and $\mu_B$ are the local mean values of $A$ and $B$, $\sigma_A^2$ and $\sigma_B^2$ are the local variances, $\sigma_{AB}$ is the local covariance between $A$ and $B$, and $C_1 = 0.01^2$ and $C_2 = 0.03^2$ are constants that stabilized the division. Equation (14) was applied in each 7 × 7 uniform window as the window slid over the two maps, and the SSIM values calculated from all 7 × 7 windows were averaged to give the final SSIM value. The reconstruction loss was calculated from SSIM between the reconstructed image $\hat{X}$ and the input image $X$:

$$L_{\text{R}} = 1 - \text{SSIM}\left(\hat{X}, X\right) \tag{15}$$

Finally, the coefficient and reconstruction losses were combined to obtain the total loss used for error backpropagation:

$$L = L_{\text{C}} + 0.05 L_{\text{R}} \tag{16}$$

To quantify how accurately the diffractive processors reproduce the digital wavelet transform, the output and the ground-truth coefficient maps were compared using the peak signal-to-noise ratio (PSNR) and SSIM. The PSNR is defined as follows:

$$\text{PSNR} = 10 \log_{10}\left(\frac{1}{\text{MSE}}\right) \tag{17}$$

where MSE is the mean squared error defined in Equation (11), with the input images scaled to the range [0, 1]. The SSIM was calculated with Equation (14), where $A$ and $B$ are the output and the ground-truth coefficient maps, respectively. The SSIM and PSNR defined in Equations (14) and (17) were also used to evaluate the outputs of the multi-focus image fusion and image denoising tasks against the corresponding ground truths.

**Preparation of image datasets:** We trained the diffractive wavelet processors on 90,000 grayscale patches of 28 × 28 pixels cropped at random positions from the 300 images formed by combining the 200 training and 100 validation images of the Berkeley Segmentation Dataset and Benchmark 500 (BSDS500, 500 images in total)[77], and evaluated them on 10,000 patches cropped in the same way from the remaining 200 images. The trained processors were additionally evaluated on 10,000 patches cropped from the DIV2K dataset, which were excluded from optimization. Each source image was converted to grayscale and scaled to the range [0, 1] before processing in the processor.

The ground-truth maps were computed by convolving each 28 × 28 pixel input patch with the convolutional kernels of the corresponding basis, which gave the two non-negative ground-truth maps $G^{(+)}(x,y)$ and $G^{(-)}(x,y)$ defined in Equation (8). Both maps followed the same 2 × 2 subband arrangement $\begin{bmatrix} \mathrm{LL} & \mathrm{LH} \\ \mathrm{HL} & \mathrm{HH} \end{bmatrix}$. When a convolutional kernel extended beyond a patch boundary, the missing samples were taken from the opposite edge of the patch, which kept each subband at 14 × 14 pixels. No normalization, scaling or other modification was applied to the ground-truth coefficients, therefore each subband kept its own amplitude scale. The ground-truth maps of all four bases were calculated from the same input patches and data split.

For the multi-focus image fusion task, we used all 710 image pairs from the Real-MFF dataset[81], each pair containing two photographs of the same scene focused on the foreground and the background, respectively, together with a single all-in-focus reference image of that scene. To allow the processed patches to be blended seamlessly, the two source images were divided into 28 × 28-pixel patches with a stride of 14 pixels, which resulted in 50% overlap between adjacent patches.

For the training of the multi-level wavelet convolutional neural network that used our diffractive wavelet processors, we prepared a hybrid dataset consisting of three parts: (i) the 200 training images of BSDS500, (ii) the 800 high-resolution images of DIV2K, and (iii) all 4,744 images of the Waterloo Exploration Database[88], which is distinguished by the diversity of real-world image content and supplied our training set with a broad range of natural images. From each training image we extracted four non-overlapping patches of $28 \times 28$ pixels at positions randomly sampled from a grid, so that the four patches covered different parts of the image and every image of the hybrid dataset entered the training stage, which contained 22,976 patches in total. Each optical processor accepted only a $28 \times 28$ input, so the high-resolution output of the preceding stage was either divided into $28 \times 28$ patches that entered the processor separately or downsampled to a single $28 \times 28$ grid. The output of the preceding stage contained hundreds of channels, and each channel would have produced many $28 \times 28$ patches, so hundreds to thousands of patches would have entered the optical processors, increasing the number of optical forward passes proportionally and making the training computationally expensive. We therefore downsampled the output of the preceding stage to $28 \times 28$ before it entered each optical processor. To keep this downsampling from discarding input information, each forward pass of the network took a single $28 \times 28$ patch as input. Because the noise algorithm could not be decoupled across different regions of an image, we added the noise to the entire $112 \times 112$ region centred on the patch. Then the noisy patch and its clean counterpart was upsampled to a $240 \times 240$ canvas with bicubic interpolation, which matched the input size of the released network, so the convolutional layers kept their design sizes and parameter counts. We used additive white Gaussian noise with a standard deviation of 25/255, which is the noise level of the released denoising model[74].

For evaluating the denoising performance of the trained network, we used a separate test set consisting of the 68 images of BSD68, which is a subset of the Berkeley Segmentation Dataset and one of the test sets of the released denoising model. All $112 \times 112$ pixel regions of the non-overlapping grid were cropped from these 68 images, with each region containing 49 patches of $28 \times 28$ pixels at a stride of 14 pixels.

For the experimental demonstration in Figure 8, we tested seven QuickDraw84 input images. Each input image was tested using a separately trained network. Five of these seven networks each had a training set of only one image. This single-image training ensured overfitting and the best simulated result on each training image. We used the five overfitted training images as the experimental test inputs to reduce the error introduced by the simulation. The other two networks were trained to evaluate generalization. One was trained on 22 laptop images. The other was trained on 28 T-shirt images. Each was tested on one separate test image of the same class. These test images were not used during training. All input images were $28 \times 28$ pixels and were upsampled to $80 \times 80$. The $80 \times 80$ images were then subjected to grayscale dilation with a radius of 2 pixels. We applied a one-level Haar discrete wavelet transform to each dilated $80 \times 80$ input image and retained the LH subband from the four resulting $40 \times 40$ subbands. We then bilinearly upsampled the $40 \times 40$ LH coefficients to $80 \times 80$. In the 0–255 grayscale range, positive LH coefficients were mapped to a strong-light band spanning gray levels 220–255. Negative LH coefficients were mapped to a weak-light band spanning gray levels 40–75. The encoded $80 \times 80$ maps served as the ground-truth maps for training and evaluation. In the experimental measurements, a fog-like noise appeared in the output. We attributed this fog-like noise to the ground-truth pixel intensity relative to the input. The ground-truth pixel intensity relative to the input fell short of the diffraction efficiency required by the experimental measurement, so the network added the fog-like noise to reach the efficiency target during the training. For each of the seven networks, we multiplied its training and test ground-truth maps by the same fixed factor before feeding the input images into the network. This scaling ensured that the efficiency computed from the ground-truth maps and the input images met the experimental requirement.

**Training and digital implementation of the dual-route diffractive wavelet processors:**

We first trained the signed Haar processors from randomly initialized phase profiles. Their learned phase profiles then initialized the corresponding processors for the db2, coif1, and bior2.2 wavelets, which were refined using their respective coefficient targets. The phase profiles and the trainable amplitude gain were updated jointly with the Adam optimizer using a batch size of 16. A learning rate of 0.001 was used for the final refinement of the Haar processors, which took 120 epochs and approximately 5 h. For the other three wavelets, the learning rate decreased from $3 \times 10^{-4}$ to $3 \times 10^{-5}$ over 30 epochs, thereby adapting the phase profiles to the new coefficient targets without losing the structure learned from the Haar targets. The optimized phase profiles that achieved the lowest validation loss were retained for subsequent testing. All simulations were conducted using Python 3.11 and PyTorch 2.5.0 on a workstation equipped with a single NVIDIA GeForce RTX 5080 GPU.

For multi-focus image fusion, the two different focus depth source images $F$ and $N$ were independently transformed into signed coefficient maps $C_F$ and $C_N$. Local focus activity was calculated from the three detail subbands of each source:

$$D_k(x,y) = \left|C_k^{\mathrm{LH}}(x,y)\right| + \left|C_k^{\mathrm{HL}}(x,y)\right| + \left|C_k^{\mathrm{HH}}(x,y)\right|, k \in \{F, N\} \tag{18}$$

To keep the comparison between the two sources robust against isolated noisy coefficients, a Gaussian kernel $g_\sigma$ with $\sigma = 1$ smoothed the activity maps:

$$A_k(x,y) = g_\sigma(x,y) * D_k(x,y) \tag{19}$$

A binary focus map was then formed by assigning one source to every pixel position, selecting $F$ where $A_{\mathrm{F}}(x,y) \geq A_{\mathrm{N}}(x,y)$ and $N$ elsewhere. Gaussian filtering of this binary map converted the hard decision into a continuous weight map $w(x,y)$ in the interval [0,1], so that the fused image changed gradually between the two sources instead of switching abruptly at the boundary between focused regions. The subbands of the two sources were then fused with this weight map:

$$C_{fs}^{b}(x,y) = w(x,y)C_{\mathrm{F}}^{b}(x,y) + \left(1 - w(x,y)\right)C_{\mathrm{N}}^{b}(x,y), b \in \{\mathrm{LL}, \mathrm{LH}, \mathrm{HL}, \mathrm{HH}\} \tag{20}$$

where $C_{fs}^{b}(x,y)$ represents the fused wavelet coefficient maps. After the inverse wavelet transform for the fused coefficient map, overlapping reconstructed patches were combined by a weighted average using a two-dimensional Hanning window with a minimum weight of 0.05 on the padded canvas. To ensure that patches covered the image up to the right and bottom edges, the image was padded by mirroring the pixels at those edges, thus the combined result was finally cropped back to the original dimensions.

The multi-level wavelet convolutional neural network was modified so that the optical wavelet processors performed the wavelet transform in place of the wavelet-transform nodes. In this modified data flow the convolutional layers, batch-normalization layers, activation functions, residual connections and inverse Haar transforms were the ones of the original network, and only the wavelet-transform nodes were replaced by the optical processor. At each replaced node, the convolved feature map was downsampled to 28 × 28 pixels to match the input interface of the optical processor and passed through the same positive and negative phase profiles of the optical processor. The optical output was then enlarged back to the original size of the feature map. The 2 × 2 subband arrangement of the optical output was split into four separate channels to match the input of the subsequent convolutional layers of the released network. We initialized the modified network from the model released by the authors of the multi-level wavelet convolutional neural network for the same task, so that the convolutional and batch-normalization layers kept the feature extraction already learned for denoising. The released model and our modified network shared the same set of learnable tensors, because the wavelet-transform nodes carried no weights of their own in either version. We then froze the optical wavelet processor at the phase profiles obtained in a separate training, leaving the convolutional and batch-normalization layers of the released network as the only trainable part.

The first Haar-transform node received the image in the domain of the released network, where the image $p$ was represented as $x = 4p - 2 \in [-2, 2]$, whereas the optical wavelet processors were trained on the nonnegative image $p \in [0, 1]$. Since the Haar transform is linear, the coefficients of $x$ follow from the coefficients of $p$ as:

$$C_1 = 4H(p) - H(2) \tag{21}$$

where $H$ is the Haar transform of the released network and $C_1$ are the coefficients supplied to the first convolutional stage of the network. Consequently, the optical processor did not need to process $x$ and was required to provide only ($H(p)$). The second and third Haar-transform nodes received feature maps that had passed through a rectified linear activation, so the feature maps were non-negative and needed no conversion of the signed representation. To match the input range of the optical processors, the feature maps were divided by the maximum value before entering the optical processors, and the transform output was multiplied by the same value to restore the original range.

**Details of the experiment:** Since the beam did not propagate perpendicular to the diffractive layers but travelled between successive planes at a tilted angle, the free-space propagation was modelled with the off-axis angular spectrum method instead of the conventional angular spectrum propagation, expressed as follows:

$$\tilde{U}_{\text{off}}\left(f_x, f_y, d\right) = \tilde{U}\left(f_x + f_{x0}, f_y + f_{y0}\right) \exp\left(j2\pi\left(f_x x_0 + f_y y_0\right)\right) H\left(f_x + f_{x0}, f_y + f_{y0}, d\right) \tag{22}$$

Here, $\tilde{U}_{\text{off}}\left(f_x, f_y, d\right)$ denotes the off-axis angular spectrum, $f_x$ and $f_y$ specify the spatial frequencies along the $x$ and $y$ directions, $f_{x0}$ and $f_{y0}$ arise from the lateral displacement $\left(x_0, y_0\right)$ as the carrier frequencies, and $H$ is the transfer function of Equation (2) taken at the shifted frequencies.

Apart from the off-axis propagation of the angular spectrum, the gain $\gamma$ defined in Equation (9) was excluded from the training and we normalized the output image and the ground truth before computing the loss to keep the detected intensity of the output image in the experiment robust. The training loss still combined the MSE and SSIM terms in the proportion of Equation (16). However, because the ground truth of this experiment was computed to obtain a single subband, the weights that Equation (12) assigns to the four subbands were removed, and the mean squared error was computed with the definition of Equation (11). To better meet the detection requirement of the experiment, an additional loss term was introduced for the diffraction efficiency, expressed as follows:

$$L_{\text{eff}} = w_{\text{eff}} \max\left(0, 1 - \frac{\sum O_{\text{out}}}{\eta_{\text{t}} \sum I_{\text{in}}}\right) \tag{23}$$

where $w_{\text{eff}}$ sets the weight of the term, $O_{\text{out}}$ is the intensity integrated over the output plane, $I_{\text{in}}$ is the intensity of the uniform illumination at the input plane, and $\eta_{\text{t}}$ gives the target efficiency. In this experiment, the target efficiency was set to 30% and the penalty applied only while the diffraction efficiency stayed below this value.

For the simulation, the input and output images each contained 80 × 80 pixels, and the finest sampling grid of the model was explicitly set equal to the 3.6 μm × 3.6 μm unit size of the SLM (UPOLabs, China) to match the physical modulation scale. Each modulation-plane neuron had a physical size of 14.4 μm, the pixels of the input and output planes were assigned the same size as one neuron, and the input images were zero-padded to the size of a modulation plane, keeping the input and output planes in the same geometric alignment with the modulation plane as in the experiment. To hold the field diffracted beyond a plane inside the computational window, a margin of 100 grid points was added around each plane. For the experiment, illumination was generated by a supercontinuum laser (SC-PRO-M, YSL Photonics) with spectral filtering optics, and the beam was shaped by a pair of lenses. The phase-modulating SLM and parallel mirror were each held on a motorized rotation stage and an independent three-axis translation stage, which set the incidence angle to the designed value and kept the two surfaces at the same height and the designed separation. With the two components aligned, the beam covered each phase-modulation plane loaded on the SLM throughout the multiple reflections, and the detection path used a second reflective mirror and another pair of lenses to project the output onto the CMOS detector. Taken together, these arrangements brought the experimental conditions close to the simulated conditions, and the trained phase profiles therefore operated as designed.

# DECLARATIONS

## Availability of data and materials*:*

The data that support the findings of this study are available from the corresponding author upon reasonable request. The Supporting Information is available free of charge *via* OSA.

## Competing interests

The authors declare no competing financial interest.

## Funding

This research was supported by National Natural Science Foundation of China (No. 62535008; grant no. 62405076); the Guangdong Major Project of Basic Research (2025B0303000008); the Guangdong Provincial Key Laboratory of Semiconductor Optoelectronic Materials and Intelligent Photonic Systems (no. 2023B1212010003); the Guangdong Provincial Quantum Science Strategic Initiative (no. GDZX2306002); the Shenzhen Science and Technology Program (JCYJ20240813104929039, JCYJ20250604145557075); the Guangdong Basic and Applied Basic Research Foundation (no. 2025A1515011713). J.H. was also supported by the Research Funding of Key Laboratory of Photonic Technology for Integrated Sensing and Communication, Ministry of Education, Guangdong University of Technology, Guangzhou.

## Authors’ contributions

J.H. conceived the initial idea. Y.W., X.Y., Y.S. and S.H. performed the design and training of the model assisted by J.H., X.C., and T.C. and performed the analysis of the resulting models. Y.W., Y.S. X.Y. and S.H. conducted the imaging test. All the authors contributed to the preparation of the manuscript. J.H., K.W., Y.F., G.Q., C.J. and R.L. supervised the research.

## Authors' information

Yichuan Wang, Yuxiang Sun, Xuan Yu, and Shengjie He contributed equally to this work.

Corresponding Author:

*Phone: +86-13923757674. E-mail: hujingtian@hit.edu.cn. (J. Hu)

**ORCID**

Yichuan Wang: 0009-0000-4664-1899

Xuan Yu: 0009-0002-5564-2812

Yuxiang Sun: 0009-0009-5516-8453

Shengjie He: 0009-0002-5262-5494

Xingzhe Cui: 0009-0005-7157-3046

Tao Chen: 0009-0000-9757-2213

Kaiyang Wang: 0000-0001-6052-6408

Geyang Qu: 0000-0002-5607-7467

Jingtian Hu: 0000-0002-0528-6250

# SUPPORTING INFORMATION

# Intelligent Visual Information Processing by Diffractive Wavelet Transforms

*Yichuan Wang,[1#] Yuxiang Sun,[1#] Xuan Yu,[1#] Shengjie He,[1#] Xingzhe Cui,[1] Tao Chen,[2] Kaiyang Wang,[1] Yubin Fan,[1,3] Geyang Qu,[1] Chunlin Ji,[4] Ruopeng Liu,[4] and Jingtian Hu [1,5,6*]*

[1]Ministry of Industry and Information Technology Key Lab of Micro-Nano Optoelectronic Information System, Guangdong Provincial Key Laboratory of Semiconductor Optoelectronic Materials and Intelligent Photonic Systems, Harbin Institute of Technology, Shenzhen, China.

[2]School of Science and Engineering, The Chinese University of Hong Kong (Shenzhen), Shenzhen, Guangdong, China.

[3]Pengcheng Laboratory, Shenzhen, China.

[4]Kuang-Chi Institute of Advanced Technology, Shenzhen, China

[5]Quantum Science Center of Guangdong-Hong Kong-Macao Greater Bay Area, Shenzhen, China.

[6]Key Laboratory of Photonic Technology for Integrated Sensing and Communication, Ministry of Education, Guangdong University of Technology, Guangzhou, China.

[#] equal contribution

*email: hujingtian@hit.edu.cn

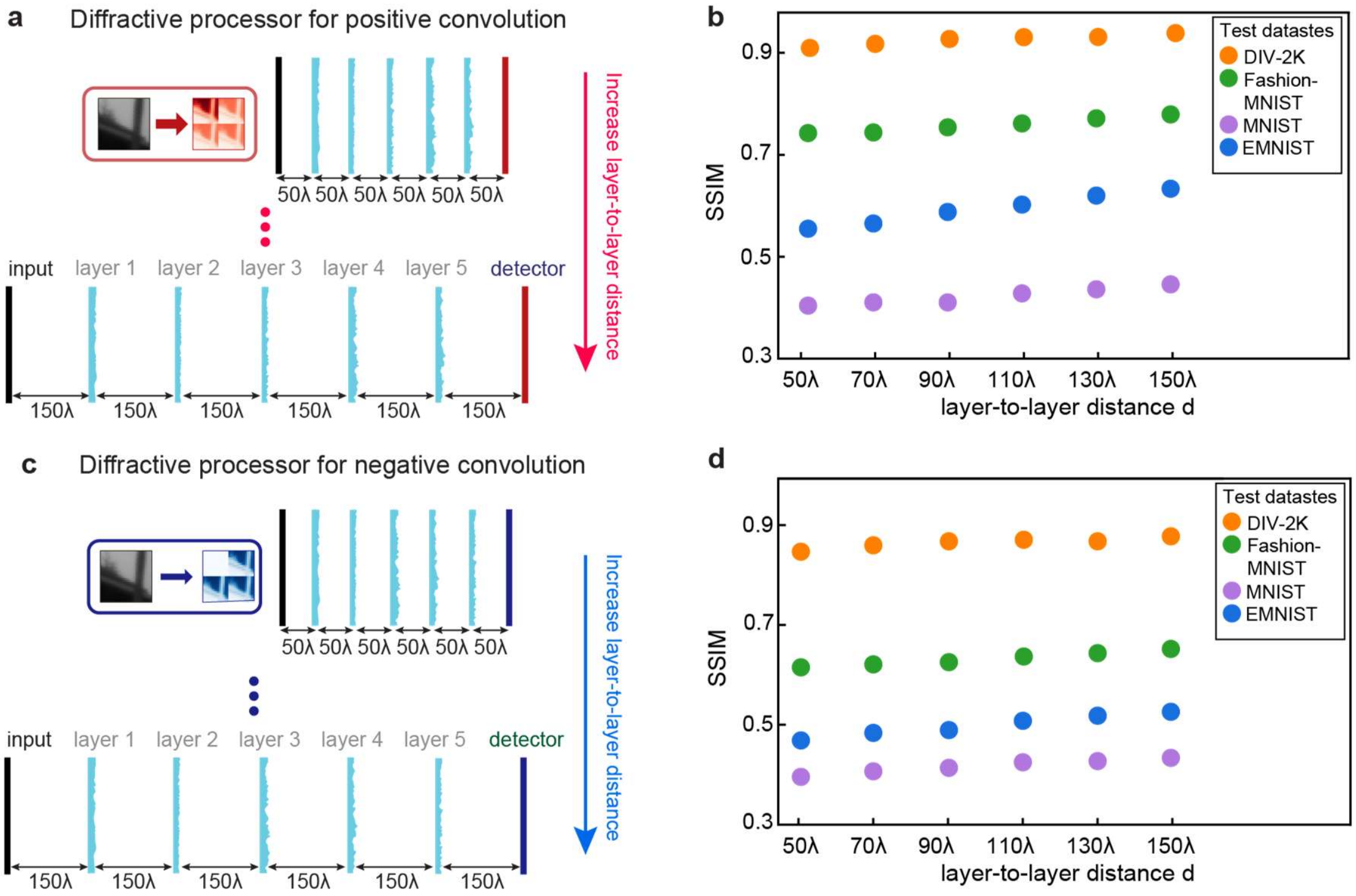

**Figure S1: Haar wavelet processors: effect of the inter-layer distance.** (**a**) Diffractive processor for positive convolution, in which the distance between successive layers is varied from $50\lambda$ to $150\lambda$ while the input-to-first-layer and last-layer-to-detector distances are fixed at $150\lambda$. (**b**) SSIM evaluated on unseen test datasets as a function of the inter-layer distance. (**c**) Diffractive processor for negative convolution with the same range of inter-layer distances. (**d**) Corresponding SSIM as a function of the inter-layer distance. The four test datasets are DIV2K, Fashion-MNIST, MNIST and EMNIST.

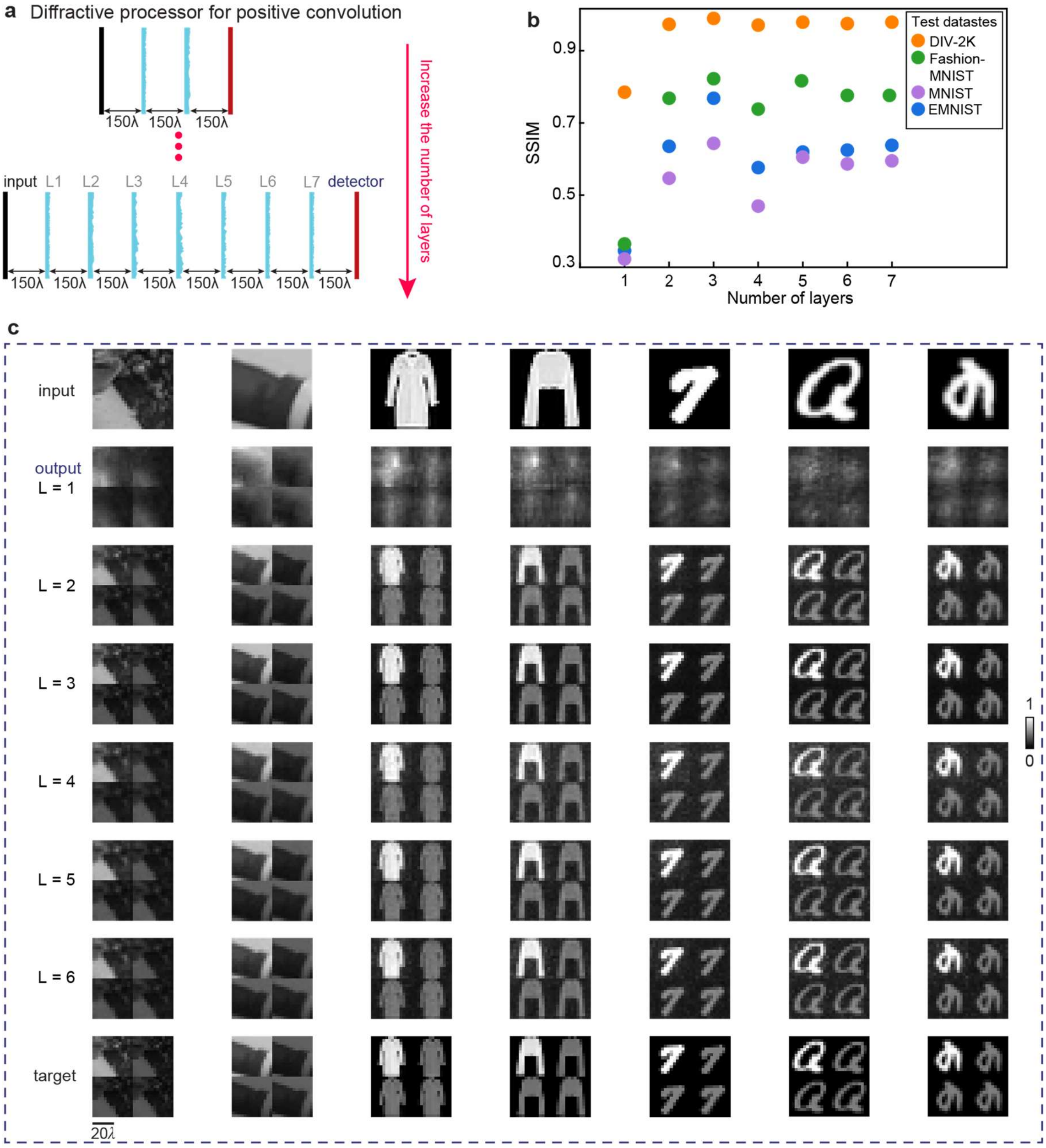

**Figure S2: Haar wavelet processors: effect of the number of diffractive layers.** (**a**) Diffractive processors in which the number of layers is varied from one to seven, together with the SSIM evaluated on unseen test datasets as a function of the number of layers. (**b**) SSIM of the positive and negative routes for the four test datasets, namely DIV2K, Fashion-MNIST, MNIST and EMNIST. (**c**) Output images obtained with different numbers of layers, shown together with the input and the target. The layer-to-layer distance is $150\lambda$.

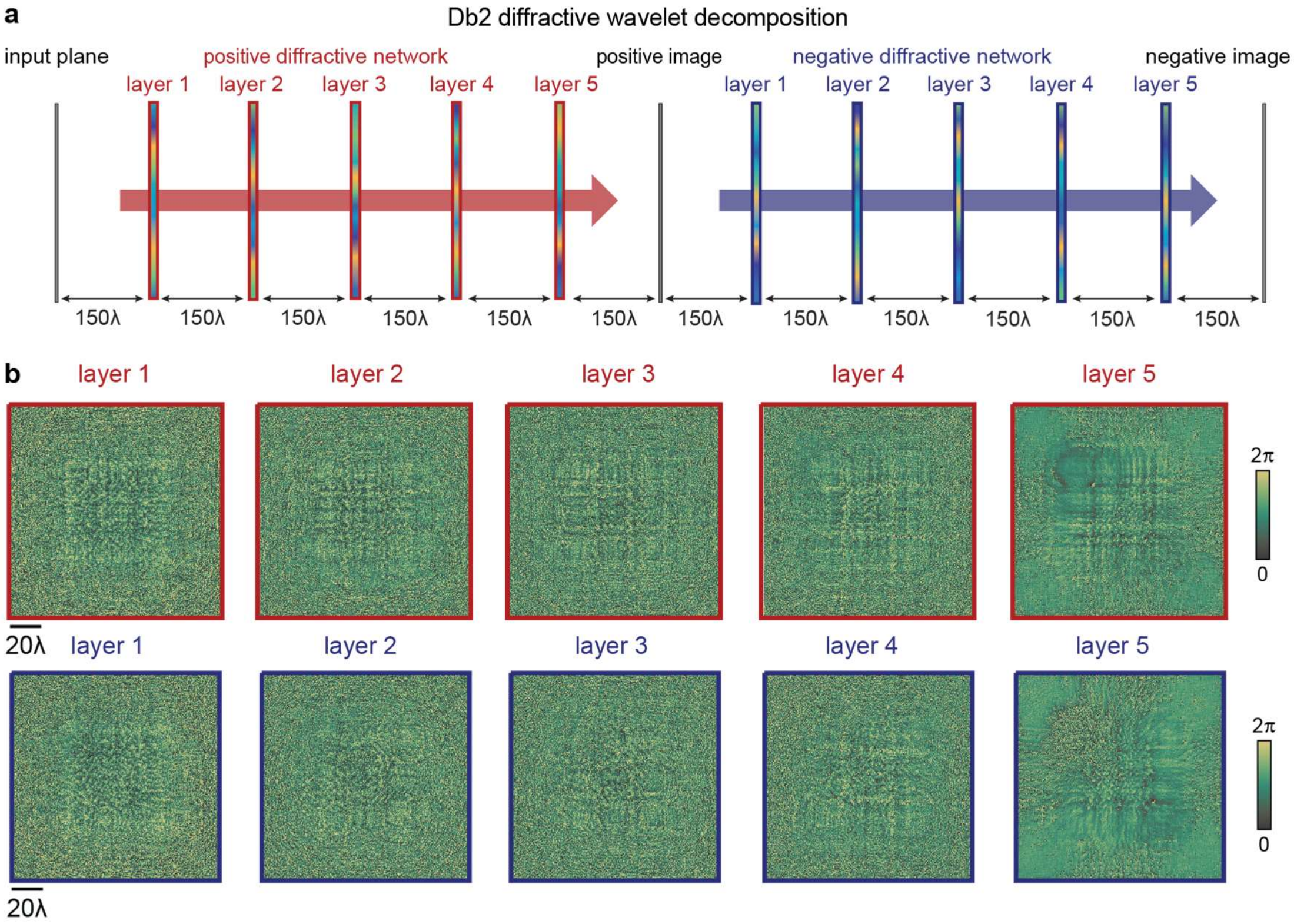

**Figure S3: Trained phase profiles of the Db2 wavelet processors.** The five diffractive layers of the positive and the negative route are shown. The phase values are mapped from 0 to $2\pi$. The two routes implement the positive and the negative parts of the wavelet transform, and their outputs are subtracted to recover the signed wavelet coefficients.

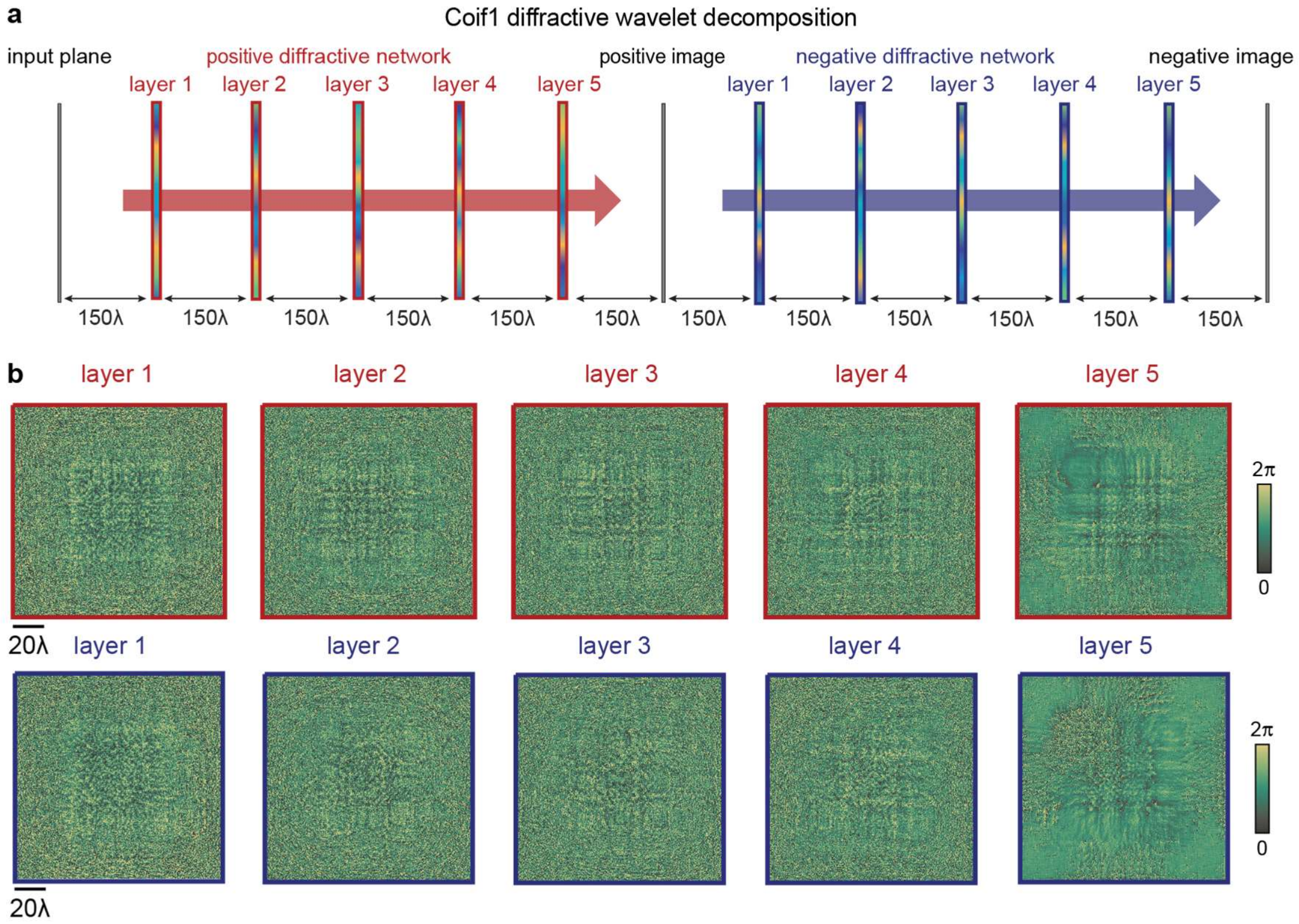

**Figure S4: Trained phase profiles of the Coif1 wavelet processors.** The five diffractive layers of the positive and the negative route are shown. The phase values are mapped from 0 to $2\pi$. The two routes implement the positive and the negative parts of the wavelet transform, and their outputs are subtracted to recover the signed wavelet coefficients.

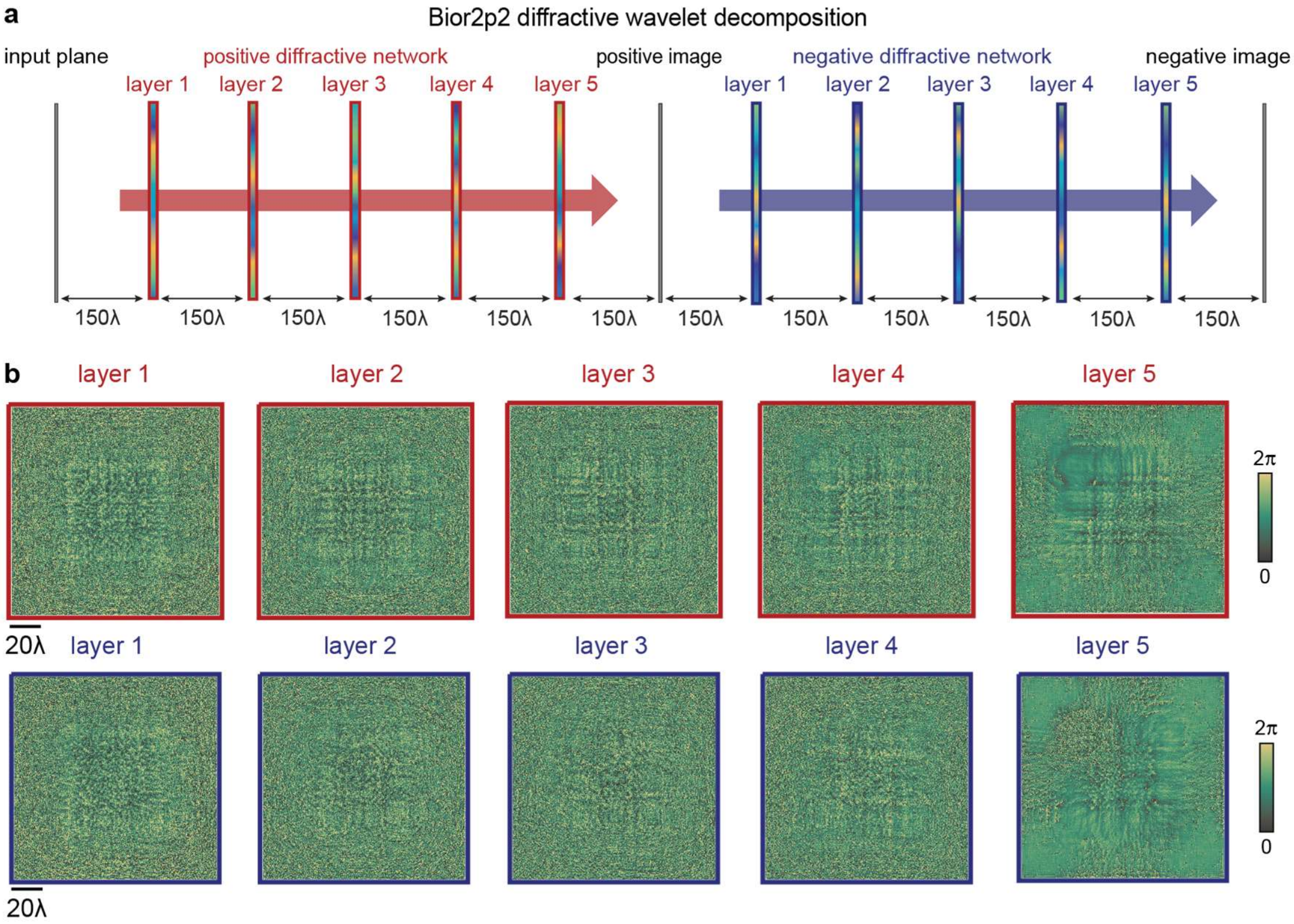

**Figure S5: Trained phase profiles of the Bior2p2 wavelet processors.** The five diffractive layers of the positive and the negative route are shown. The phase values are mapped from 0 to $2\pi$. The two routes implement the positive and the negative parts of the wavelet transform, and their outputs are subtracted to recover the signed wavelet coefficients.

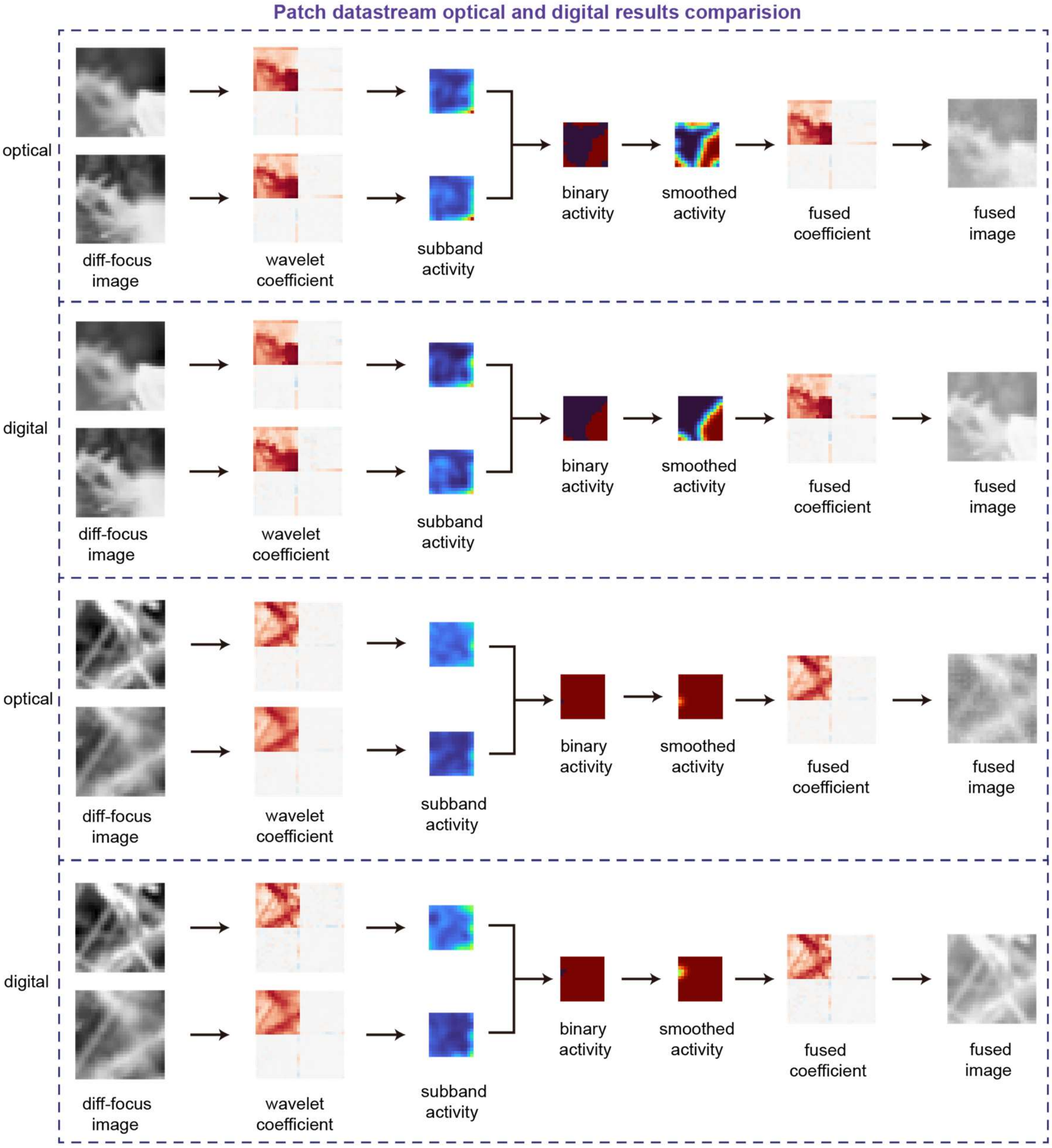

**Figure S6: Patch-wise data stream for image fusion by optical and digital computing.** For each patch, the near-focus and the far-focus inputs are transformed into wavelet coefficients, from which the subband activity, the binary activity, the smoothed activity and the fused coefficients are obtained in sequence. The fused image is reconstructed from the fused coefficients by the inverse wavelet transform. Two image pairs are shown, and the optical route is compared with the digital route for the same pair.

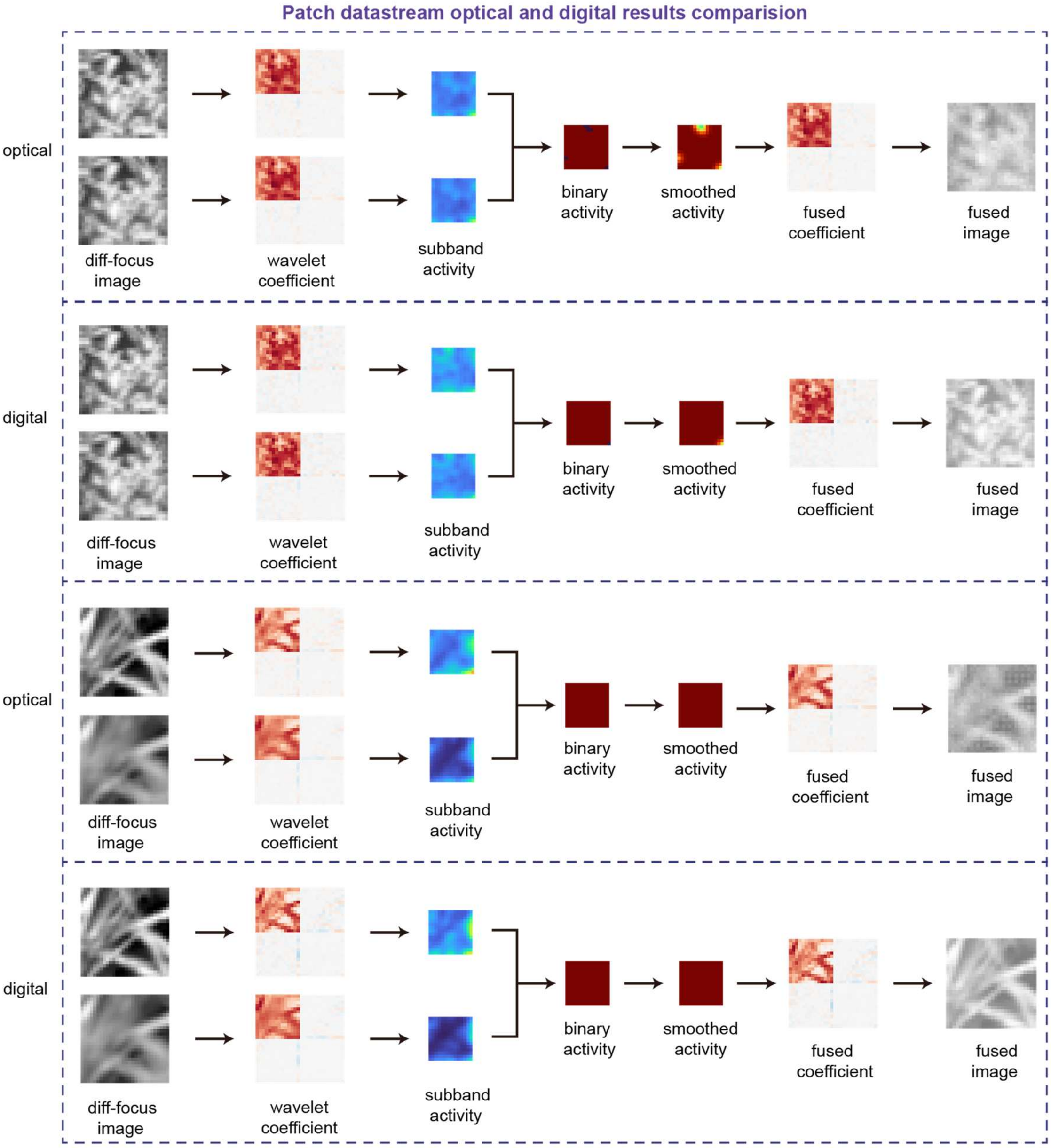

**Figure S7: Additional examples of patch-wise data stream for image fusion by optical and digital computing.** Two further image pairs are shown following the same processing sequence as Figure S6, in which the near-focus and the far-focus inputs give the wavelet coefficients, the subband activity, the binary activity, the smoothed activity, the fused coefficients and the fused image. The optical route is compared with the digital route for each pair.

**Figure S7: Patch-wise fusion datastream: additional examples.** Two further image pairs are shown

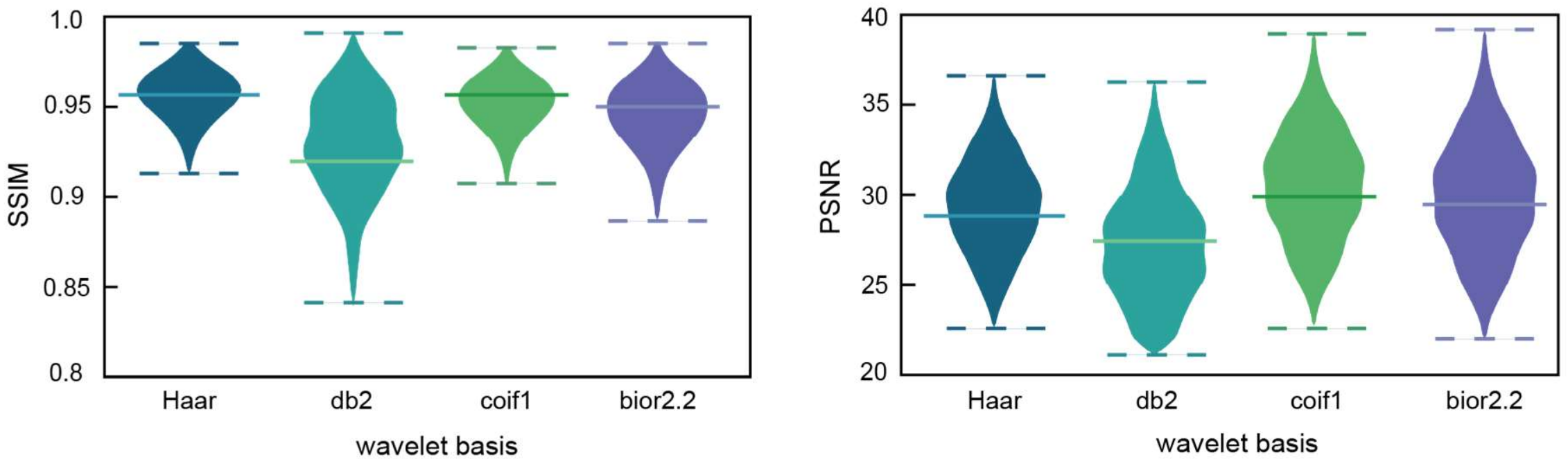

**Figure S8: Quantitative analysis of multi-focus image fusion on the Real-MFF test set.** Violin plots show the SSIM (left) and PSNR (right) distributions of the final fused images obtained with the optical route for the Haar, db2, coif1 and bior2.2 bases, evaluated against the corresponding all-in-focus ground-truth images over all 710 Real-MFF test image pairs. The width of each violin indicates the relative number of test image pairs in that interval, the solid horizontal line marks the mean value, and the dashed lines mark the minimum and maximum values.

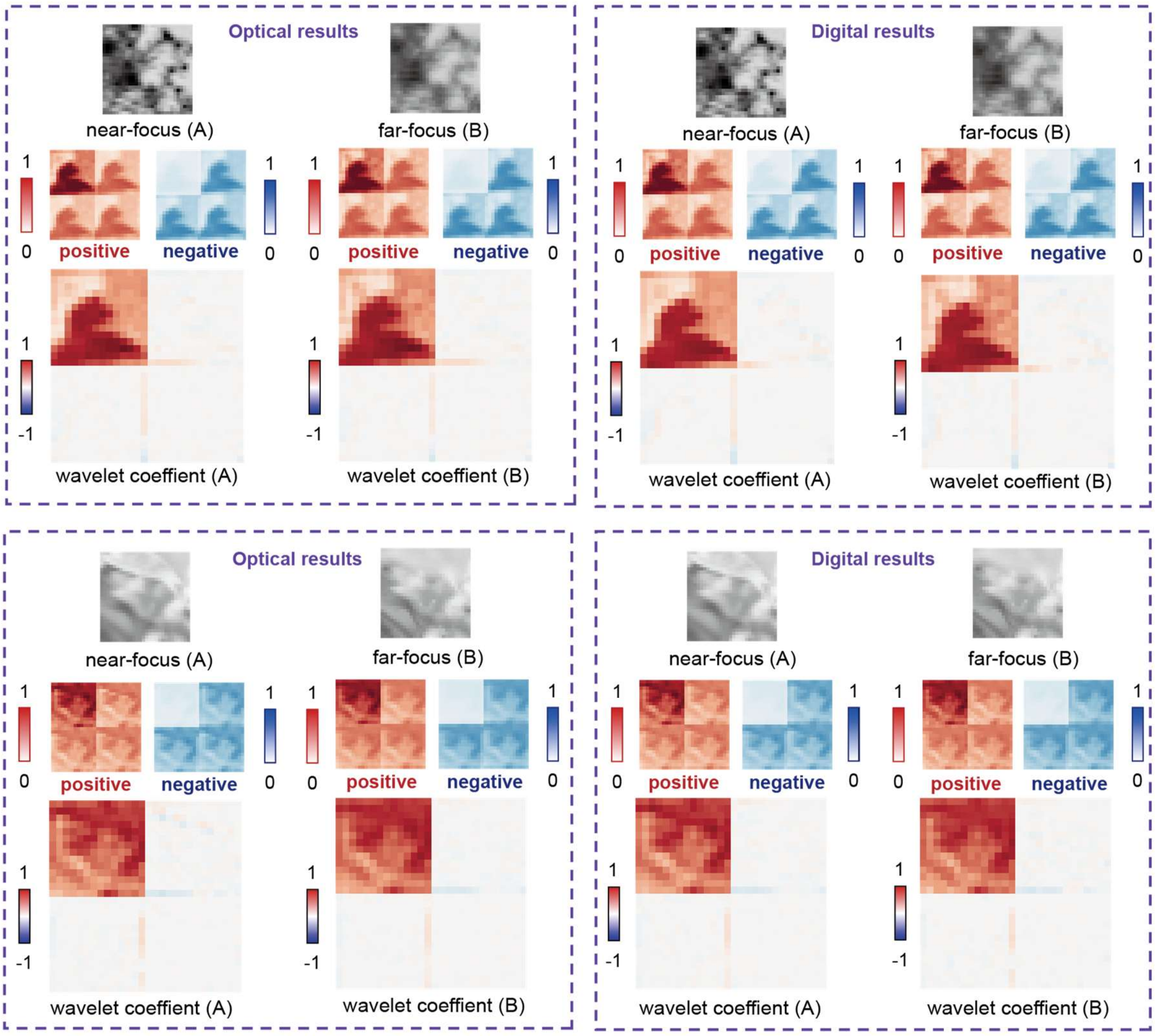

**Figure S9: Diffractive wavelet decomposition of multi-focus inputs in comparison with digitally computed results.** For two near-focus and far-focus image pairs, the positive and the negative components produced by the two routes are shown, together with the signed wavelet coefficients obtained by subtracting the negative output from the positive one. The optical coefficients closely reproduce the digital ones for both subbands of each pair.

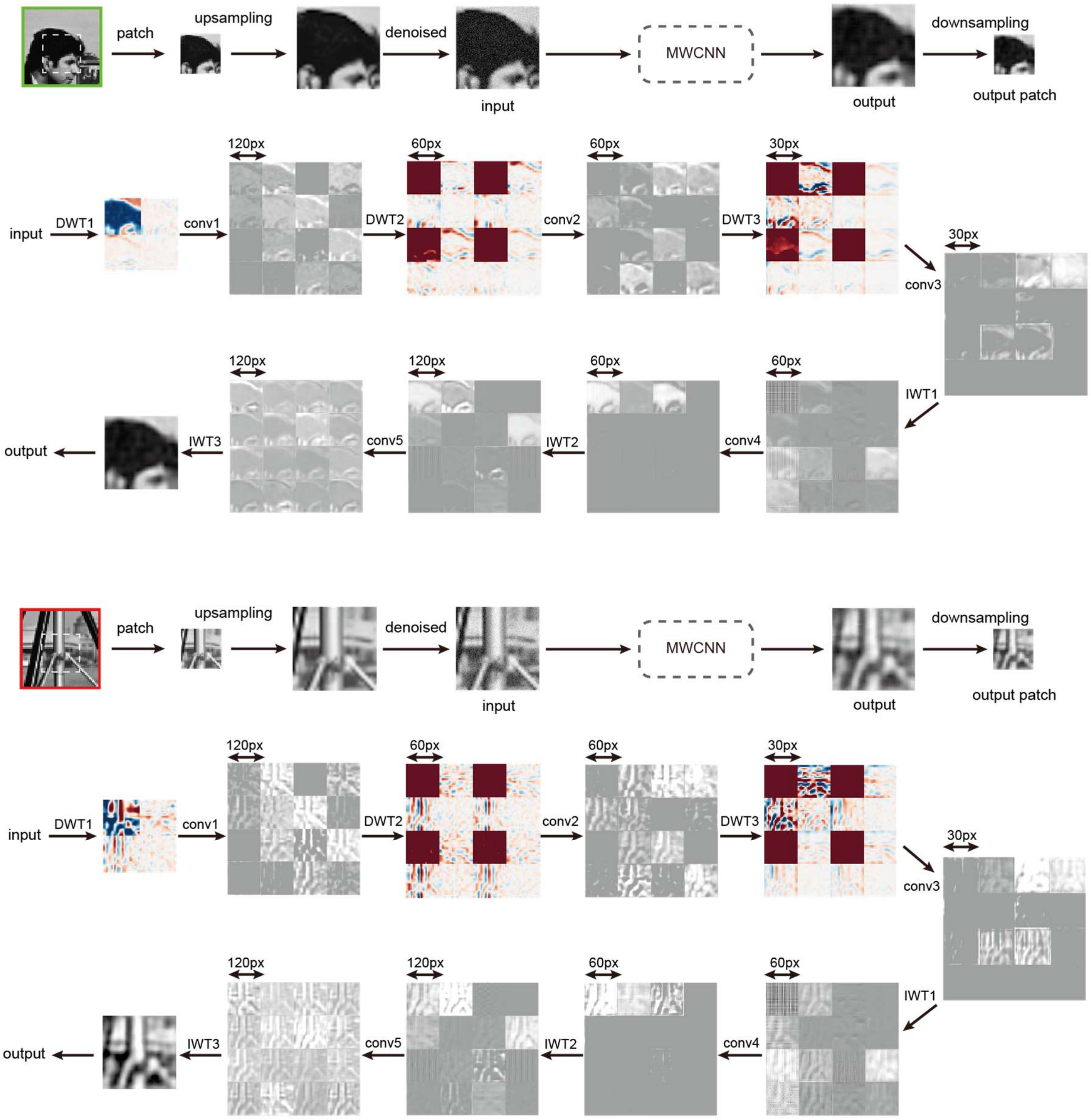

**Figure S10: Data streams of the multi-level wavelet convolutional neural network with the optical wavelet transform.** The upper diagram shows the denoising pipeline, in which each patch is upsampled, denoised by the network and downsampled to the output patch. The middle and the lower diagrams show the encoder and the decoder for two patches. In the encoder, the input is decomposed by DWT1 (Discrete Wavelet Transform), DWT2 and DWT3, and the resulting subbands are processed by conv1 to conv3 at resolutions of 120 pixels (px), 60 px and 30 px. This halving of the resolution at each DWT is inherent to the transform itself rather than caused by additional downsampling. In the decoder, the feature maps are processed by conv4 and conv5 and reconstructed by IWT1 (Inverse Wavelet Transform), IWT2 and IWT3 at resolutions of 30 px, 60 px and 120 px. Likewise, the doubling of the resolution at each IWT is inherent to the inverse transform itself rather than caused by additional upsampling. The optical wavelet processors replace the three forward Haar-transform nodes

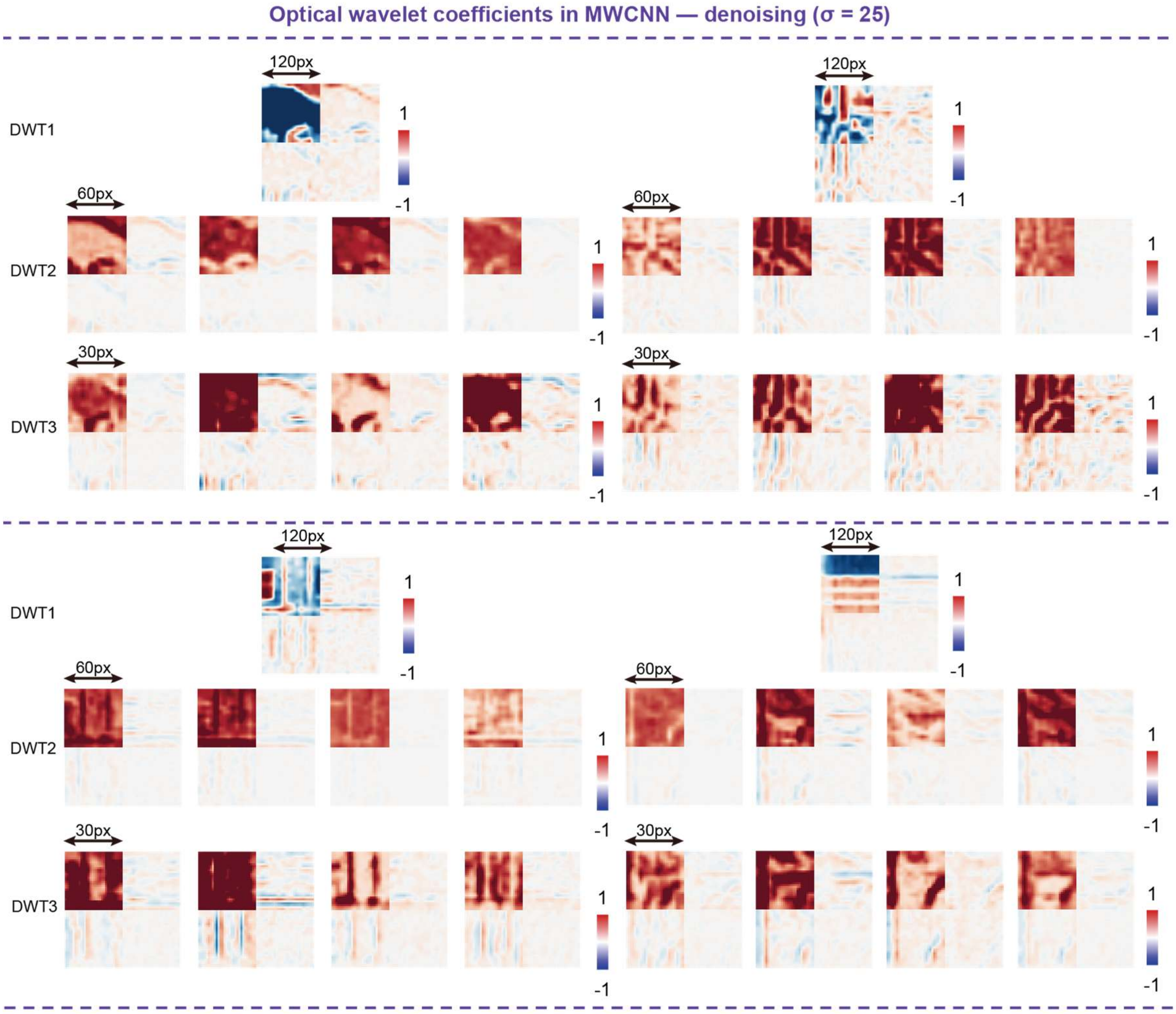

**Figure S11: Optical wavelet coefficients at each decomposition level of the denoising task.** Wavelet coefficients produced by the optical processors within the multi-level wavelet convolutional neural network for denoising at a noise level of $\sigma = 25$. The coefficients are shown at the first, second and third decomposition levels for four representative image patches, and their range is from -1 to 1.

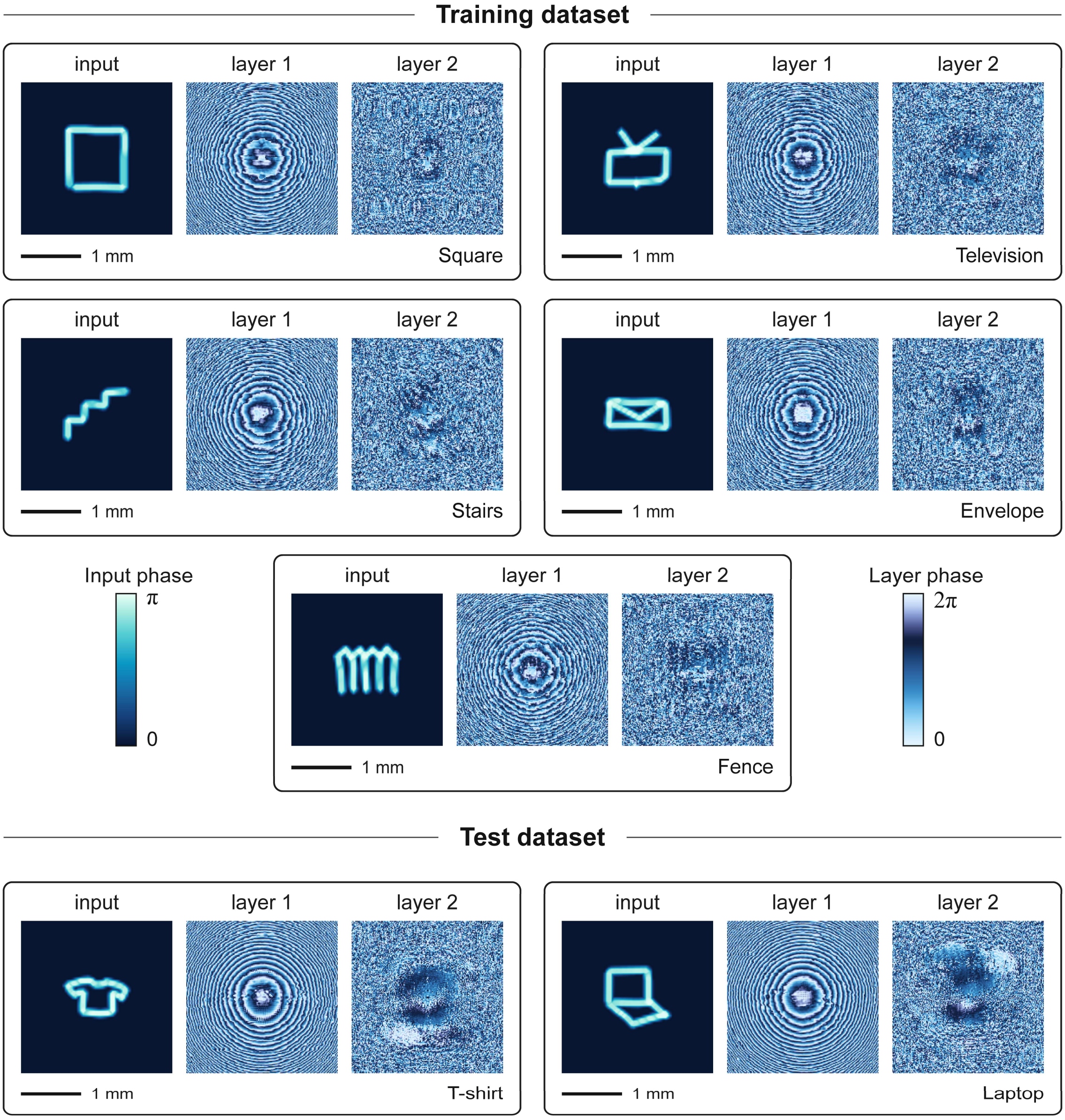

**Figure S12: Phase profiles for representative LH-subband experiments in Figure 8.** Input phase maps and the corresponding profiles of the two diffractive layers are shown for five single-image overfitting examples (square, television, stairs, envelope, and fence) and two generalization test images (T-shirt and laptop). Across all seven samples, input phase is displayed on a $0–\pi$ scale, while the diffractive layer phases are displayed on a $0–2\pi$ scale. Each $80 \times 80$ input image is encoded in the central $320 \times 320$ pixels of a $700 \times 700$ SLM panel.